\documentclass[10pt,journal,onecolumn]{IEEEtran}
\usepackage[T1]{fontenc}
\usepackage{amsmath,amssymb,amsthm}
\usepackage{booktabs,array,cite}
\usepackage[hidelinks,bookmarksnumbered=true]{hyperref}
\usepackage{bookmark}
\allowdisplaybreaks[2]
\renewcommand{\arraystretch}{1.17}
\newtheorem{theorem}{Theorem}
\newtheorem{lemma}[theorem]{Lemma}
\newtheorem{proposition}[theorem]{Proposition}
\newtheorem{corollary}[theorem]{Corollary}
\theoremstyle{definition}
\newtheorem{definition}[theorem]{Definition}
\newtheorem{example}[theorem]{Example}
\newtheorem{remark}[theorem]{Remark}
\newcommand{\F}{\mathbb F}
\newcommand{\B}{\mathcal B}

\newcommand{\A}{\mathcal A}

\newcommand{\E}{\mathbb E}
\newcommand{\one}{\mathbf 1}
\newcommand{\Span}[1]{\langle #1\rangle}
\newcommand{\CaseA}{C_{\mathrm{I}}}
\newcommand{\CaseB}{C_{\mathrm{II}}}
\newcommand{\HA}{H_{\mathrm{I}}}
\newcommand{\HB}{H_{\mathrm{II}}}
\newcommand{\binomtwo}[2]{\genfrac{[}{]}{0pt}{}{#1}{#2}_{\!2}}
\DeclareMathOperator{\Tr}{Tr}
\DeclareMathOperator{\rank}{rank}
\DeclareMathOperator{\wt}{wt}
\DeclareMathOperator{\supp}{supp}
\DeclareMathOperator{\Alt}{Alt}
\DeclareMathOperator{\rad}{rad}
\DeclareMathOperator{\RM}{RM}
\DeclareMathOperator{\im}{im}

\title{Extremal Supercodes of a Binary BCH Trace Code with Equal Weight Distributions and Different Generalized Hamming Weights}
\author{Haibo Liu, Keli Pu, and Qunying Liao%
\thanks {The work of H.B. Liu is supported by the Sichuan Natural Science Foundation with NO.2026NSFSC0138, the work of K.L. Pu is supported by the Natural Science Foundation of China with No.12361001, the work of Q.Y. Liao is supported by the Natural Science Foundation of China with No.12471494.}
\thanks{H.B. Liu, School of Applied Mathematics, Chengdu University of Information Technology, Chengdu, China (e-mail: liuhaibo@cuit.edu.cn).}%
\thanks{K.L. Pu(Corresponding author), School of Mathematics, Aba Teachers University, Sichuan, China.(e-mail: pukeli@abtu.edu.cn)}%
\thanks{Q.Y. Liao, School of Mathematical Sciences, Sichuan Normal University, Chengdu, China (e-mail: qunyingliao@sicnu.edu.cn).}}
\begin{document}
\maketitle
\begin{abstract}
This paper investigates the extent to which the weight distribution of a binary linear code determines its generalized Hamming weights.
Let $q=2^m$, where $m\ge9$ is odd, and let $\B$ denote the dual of the extended primitive binary triple-error-correcting BCH code of length $q$. We show that any linear supercode $C$ of $\B$ contained in the second-order Reed--Muller code has at most $4(2^t-1)$ words of weight $q/4$, where $t=\dim C-\dim\B\ge1$. We call $C$ extremal if equality holds. For fixed $m$ and $t$, all extremal codes have the same weight distribution. We determine the multiplicities of all ten nonzero weights and show that no extended binary cyclic code has this distribution when $m\nmid t$. The generalized Hamming weights, however, may differ. For every odd $m\ge9$, we give two constructions of extremal $[q,3m+4,q/4]_2$ codes with $t=3$ and dual distance eight. Both constructions yield the same second generalized Hamming weight, $3q/8$. Their third generalized Hamming weights are $7q/16$ and $q/2$, attained by exactly $16$ and $70$ three-dimensional subcodes, respectively. For $m\ge11$, the rank-two polar forms of any extremal code, together with zero, form a $t$-dimensional linear space. This allows us to classify the quadratic generators adjoined to $\B$. When $m=9$ and $t=3$, these forms may span more than three dimensions.
In this case, the number of unordered pairs of disjoint minimum-weight supports takes exactly four values, $42$, $66$, $90$ and $210$.
We realize all four values among eleven pairwise permutation-inequivalent $[512,31,128]_2$ codes with the same weight distribution.
\end{abstract}

\begin{IEEEkeywords}
BCH code, Reed--Muller code, weight distribution, alternating bilinear form, generalized Hamming weight, code equivalence.
\end{IEEEkeywords}

\section{Introduction}\label{sec:intro}
The weight distribution of a linear code is often used to distinguish inequivalent codes~\cite{MacWilliamsSloane1977}. For a binary linear code $C$, let $A_w(C)$ be the number of codewords of Hamming weight $w$. By linearity, $A_w(C)$ also counts the codewords at distance $w$ from any given codeword. In particular, the least positive weight gives the minimum distance, and its multiplicity gives the number of nearest neighbors of each codeword. To distinguish codes having the same weight distribution, one may examine how the supports of several codewords intersect. The significance of these intersections can be seen by considering erasures. Suppose that a set $E$ of coordinates is erased. The codewords that agree with a given codeword outside $E$ form a coset of the subcode consisting of all words supported in $E$. Hence at least $2^r$ codewords agree on the unerased positions if and only if $E$ contains the union of the supports of $r$ independent codewords. The minimum size of such a union is the $r$th generalized Hamming weight $d_r(C)$ introduced by Wei~\cite{Wei1991}. The first of these weights is the minimum distance. A difference in any of the others suffices to establish permutation inequivalence.

In the second-order Reed--Muller code, the intersections of minimum-weight supports have a simple geometric description. Let $q=2^m$, where $m\ge9$ is odd. The binary code $\RM(2,m)$ consists of the evaluation vectors of all Boolean functions of degree at most two on $\F_2^m$. Its minimum weight is $q/4$, and the supports of the words of this weight are precisely the affine subspaces of codimension two~\cite{MacWilliamsSloane1977}. Consider, for example, the coordinate products $x_1x_2$ and $x_1x_3$. Their supports meet in the $q/8$ points satisfying $x_1=x_2=x_3=1$, so the subcode they generate has support size $3q/8$. Replacing $x_1x_3$ by $x_3x_4$ leaves the two weights unchanged. The intersection now has size $q/16$, and the union has size $7q/16$. Each pair gives an upper bound on $d_2$ for a code containing it. Whether the bound is attained depends on the other independent pairs in the code.

In this paper, we consider subcodes of $\RM(2,m)$ containing the dual $\B$ of the extended primitive binary triple-error-correcting BCH code. We identify $\F_2^m$ with $\F_q$ and label the original positions by the nonzero elements of $\F_q$ and the parity position by $0$. Denoting the absolute trace from $\F_q$ to $\F_2$ by $\Tr$, we have
\begin{equation}\label{eq:base}
 \B=\left\{\,(e+\Tr(ax+bx^3+cx^5))_{x\in\F_q}:e\in\F_2,\enspace a,b,c\in\F_q\,\right\}.
\end{equation}
As $e$ and $a$ vary, $e+\Tr(ax)$ runs through all affine functions. Moreover, the maps $x\mapsto x^2$ and $x\mapsto x^4$ are linear over $\F_2$, so the remaining trace terms have degree at most two. Hence $\RM(1,m)\subseteq\B\subseteq\RM(2,m)$. Keeping the evaluation points fixed, we adjoin $t$ quadratic functions that are linearly independent modulo $\B$ and obtain a code $C$ satisfying
\begin{equation}\label{eq:interval}
 \B\subseteq C\subseteq\RM(2,m),\qquad t=\dim C-\dim\B .
\end{equation}
Since $\dim\B=3m+1$, the resulting supercode has dimension $3m+1+t$.

\subsection{Related work}
Berlekamp~\cite[pp.~488--492, Theorems~2 and~3]{Berlekamp1970} determined the weight distributions of two families of subcodes of $\RM(2,m)$. In his notation, $\mathcal A^{(3)}$ and $\mathcal B^{(3)}$ are $\B$ and $\B^\perp$, respectively. Indeed, the exponents $2,3,5$ and $1,3,5$ impose the same root conditions on a binary cyclic code. For odd $m$, the codes in his families $\mathcal A^{(u)}$ and $\mathcal C^{(u)}$ have dimension $1+um$. The dimension $3m+4$ obtained by taking $t=3$ in~\eqref{eq:interval} lies strictly between those for $u=3$ and $u=4$. By varying the defining exponents, Kasami~\cite[pp.~373--374 and 379--380, Theorems~3 and~4]{Kasami1971} compared the weight enumerators of several classes of binary cyclic codes of length $q-1$. The parity extension of his $\mathcal B_1^{(3)}$ is $\B^\perp$. Both Berlekamp~\cite[p.~499]{Berlekamp1970} and Kasami~\cite[p.~381]{Kasami1971} raised the question of permutation equivalence within their respective families.

Once the possible weights are known, their frequencies can often be determined by comparing moments, as in the work of Kasami~\cite[Lemma~3 and Sec.~3.1]{Kasami1971}. The Pless power moment identities~\cite{Pless1963} make this approach applicable even when the code has no cyclic symmetry. For subcodes of $\RM(2,m)$ containing $\RM(1,m)$, the possible weights can in turn be found from the ranks of alternating bilinear forms. Delsarte and Goethals~\cite{DG1975} studied sets of such forms with prescribed rank distances, and Goethals~\cite{Goethals1976} related them to binary quadratic codes. In fact, all words in a coset of $\RM(1,m)$ in $\RM(2,m)$ have the same polar form, whose rank determines the weight distribution of the coset. For $\B$, Luo's calculation~\cite[Lemma~3]{Luo2009} gives the two nonzero polar ranks $m-3$ and $m-1$. Li~\cite{Li2017,Li2019} used quadratic forms to study the minimum distance of primitive BCH codes and the weight distributions of second-order Reed--Muller codes and related codes.

The choice of quadratic generators also bears on the equivalence problem. Maks and Simonis~\cite{MS2000} studied inequivalent subcodes by means of spaces of bivectors of maximal rank. Ghorpade, Patil, and Pillai~\cite{GPP2009} described the linear spaces of alternating forms in which every nonzero form has rank two. More recently, Vaideeswaran, Harish, and Natarajan~\cite{VHN2025} constructed subcodes of $\RM(2,m)$ by retaining quadratic monomials whose variables belong to distinct blocks. Yong~\cite{Yong2025} used deep holes to construct codes related to triple-error-correcting BCH codes and their extensions. For the supercodes in~\eqref{eq:interval}, the rank restriction on $\B$ suggests a counting problem. Every word of weight $q/4$ has polar rank two, whereas the nonzero polar ranks in $\B$ are at least $m-3\ge6$. Thus $\B$ contains no word of weight $q/4$. Adjoining $x_1x_2$ gives four such words, namely $(x_1+a)(x_2+b)$ with $a,b\in\F_2$, since these products differ by affine functions. We are thus led to seek an upper bound on $A_{q/4}(C)$ in terms of $t$ and to investigate how much the weight distribution and the generalized Hamming weights can vary when equality holds.

\subsection{Main results}
For every code $C$ in~\eqref{eq:interval}, we show that the dual distance is eight and that
\[A_{q/4}(C)\le 4(2^t-1).\]
Each nonzero coset of $\B$ in $C$ contains either no word of weight $q/4$ or exactly four such words. In the latter case the four words have the same polar form of rank two (Theorems~\ref{thm:dual} and~\ref{thm:bound}). We call $C$ \emph{extremal} if $t\ge1$ and equality holds in the bound. Once $m$ and $t$ are fixed, this equality determines the entire weight distribution. We obtain the multiplicities of all ten nonzero weights by using the second, fourth and sixth central moments (Theorem~\ref{thm:distribution}). If $m\nmid t$, no binary code with this distribution admits an automorphism fixing one coordinate and cycling the other $q-1$ coordinates. In particular, no extended binary cyclic code has this distribution (Proposition~\ref{prop:orbits}).

For every odd $m\ge9$ and $1\le t\le m-1$, we attain the bound by adjoining the products $\ell_0\ell_1,\ldots,\ell_0\ell_t$ to $\B$, where $\ell_0,\ldots,\ell_t$ are independent linear functions. When $t=3$, we can also attain the bound by adjoining the three pairwise products $\ell_1\ell_2,\ell_1\ell_3,\ell_2\ell_3$ (Proposition~\ref{prop:construct}). Both constructions then give $[q,3m+4,q/4]_2$ codes with $28$ minimum-weight words, identical weight distributions and $d_2=3q/8$. Their third generalized Hamming weights differ. The common-factor construction gives $d_3=7q/16$, attained by exactly $16$ three-dimensional subcodes. The pairwise-product construction gives $d_3=q/2$, attained by exactly $70$ such subcodes (Theorem~\ref{thm:ghw}). Thus no code of one type is permutation equivalent to a code of the other type.

A natural question is whether these two constructions exhaust all extremal supercodes. For odd $m\ge11$, they do. For an extremal code $C$, index the cosets of $\B$ in $C$ by $a\in K=\pi(C)/\pi(\B)$ via~\eqref{eq:quotient}, where $\pi$ is polarization. For $a\ne0$, let $R_a$ be the common polar form of the four minimum words in the corresponding coset. Put $R_0=0$. The sum $R_a+R_b+R_{a+b}$ has rank at most six and is the polar form of a word in $\B$. Since $m-3>6$, this sum must vanish. Consequently $R_{a+b}=R_a+R_b$, and the forms $R_a$ constitute a $t$-dimensional linear space. Applying Theorem~\ref{thm:class}, we obtain the two types of generators described above and show that extremal codes exist precisely for $1\le t\le m-1$ (Theorem~\ref{thm:converse}).

When $m=9$, the least nonzero polar rank in $\B$ is six, and additivity can fail. For an extremal code with $t=3$, the seven nonzero elements of $K$ form the points of a Fano plane. Let $\lambda=\lambda(C)$ count the lines $\{a,b,a+b\}$ on which $R_a+R_b=R_{a+b}$. We show that $\lambda$ takes precisely the values $0,1,2,7$ and that the number of unordered pairs of disjoint minimum-weight supports is $42+24\lambda$ (Theorem~\ref{thm:lines} and Proposition~\ref{prop:J}). In this case $d_2$ is $224$ if $\lambda=0$ and $192$ otherwise (Proposition~\ref{prop:N2} and Theorem~\ref{thm:boundary}). We realize all four values of $\lambda$ among eleven extremal $[512,31,128]_2$ codes. By comparing the number of disjoint pairs and the dimension of the span of the minimum-weight words, we show that these codes belong to distinct permutation equivalence classes (Theorem~\ref{thm:eleven}). Thus at least eleven such classes have the same weight distribution.

The remainder of the paper is organized as follows. Section~\ref{sec:pre} gives the preliminaries. In Sections~\ref{sec:basic} and~\ref{sec:dist}, we prove the multiplicity bound, give two constructions attaining it and determine the weight distribution at equality. Section~\ref{sec:extreme} studies the structure of extremal codes, and Section~\ref{sec:ghw} uses generalized Hamming weights to distinguish inequivalent codes. Section~\ref{sec:examples} gives numerical examples and treats the exceptional case of length $512$. We conclude in Section~\ref{sec:conclusion} with some open problems. The appendices give details of the computations.

\section{Preliminaries}\label{sec:pre}
Throughout, $q=2^m$ with $m\ge9$ odd. We regard $V=\F_q$ as an $m$-dimensional vector space over $\F_2$ and write $V^*$ for its dual. All spans, dimensions, and ranks are over $\F_2$ unless stated otherwise. We denote the span of $v_1,\ldots,v_j$ by $\Span{v_1,\ldots,v_j}$. For codes of length $q$, we index the coordinates by $V$ and identify each Boolean function with its vector of values. Products of functions are taken pointwise. Table~\ref{tab:notation} lists the recurring symbols and the places where they are defined. When the code is clear, we omit the argument $C$ in $d_r(C)$, $N_r(C)$, $H(C)$, $\lambda(C)$ and $J(C)$.
\begin{table}[!ht]
\centering
\caption{Notation used throughout the paper.}\label{tab:notation}
\small
\renewcommand{\arraystretch}{1.08}
\setlength{\tabcolsep}{3pt}
\begin{tabular*}{\linewidth}{@{\extracolsep{\fill}}lll@{}}
\toprule
\textbf{Symbol} & \textbf{Meaning} & \textbf{Reference}\\
\midrule
\multicolumn{3}{@{}l}{\textbf{Codes and coordinates}}\\
$m,\ q=2^m$ & Odd extension degree $m\ge9$ and code length $q$ & Sec.~\ref{sec:intro}\\
$V=\F_q,\ V^*$ & Coordinate set viewed as a binary vector space, and its dual & Sec.~\ref{sec:pre}\\
$\Tr,\ \Span{\cdot}$ & Absolute trace to $\F_2$ and linear span over $\F_2$ & Sec.~\ref{sec:pre}\\
$\RM(j,m),\ \A$ & Binary Reed--Muller code of order $j$ and affine code $\A=\RM(1,m)$ & Def.~\ref{def:trace}\\
$\B,\ C$ & BCH trace code and a supercode $\B\subseteq C\subseteq\RM(2,m)$ & \eqref{eq:base}, \eqref{eq:interval}\\
$t,\ L,\ M$ & $t=\dim C-\dim\B$, $L=|C/\B|=2^t$ and $M=|C|=2Lq^3$ & \eqref{eq:interval}, \eqref{eq:scales}\\
$C_{\mathrm{I}}(t),\ \CaseA,\ \CaseB$ & Common-factor code, $\CaseA=C_{\mathrm{I}}(3)$, and pairwise-product code & \eqref{eq:typeI}, \eqref{eq:typeII}\\
\addlinespace[3pt]
\multicolumn{3}{@{}l}{\textbf{Weights and subcode supports}}\\
$[n,k,d]_2$ & Binary linear code of length $n$, dimension $k$ and minimum distance $d$ & Def.~\ref{def:code}\\
$C^\perp,\ \one$ & Dual code and all-one word & Def.~\ref{def:code}\\
$\supp(c),\ \wt(c)$ & Set of nonzero positions of $c$ and its cardinality & Def.~\ref{def:code}\\
$A_w(Y),\ W_C(z)$ & Number of words of weight $w$ in $Y$ and weight enumerator of $C$ & Def.~\ref{def:code}\\
$\supp(D),\ d_r(C)$ & Union of supports in $D\le C$ and its minimum size over $\dim D=r$ & \eqref{eq:ghw}\\
$N_r(C)$ & Number of $r$-dimensional subcodes of $C$ with support size $d_r(C)$ & Def.~\ref{def:ghw}\\
$H(C),\ \HA(t),\ \HB$ & Span of the minimum words of $C$, $C_{\mathrm{I}}(t)$ and $\CaseB$, respectively & \eqref{eq:H}, \eqref{eq:split}, \eqref{eq:even}\\
$\operatorname{Rep}_b,\ \mathcal E_8$ & Repetition of each coordinate $b$ times and the length-eight even-weight code & Prop.~\ref{prop:spans}\\
$\binomtwo{t}{r}$ & Number of $r$-dimensional subspaces of $\F_2^t$ & \eqref{eq:gauss}\\
\addlinespace[3pt]
\multicolumn{3}{@{}l}{\textbf{Polar forms and cosets}}\\
$\Alt(V),\ \pi(f)$ & Space of alternating bilinear forms on $V$ and polar form of $f$ & Def.~\ref{def:polar}\\
$\rho_R,\ \rad R$ & Linear map $V\to V^*$ given by $x\mapsto R(x,\cdot)$ and its kernel & Def.~\ref{def:polar}\\
$\nu=\rank R$ & Rank of the polar form $R$, equal to $\dim(\im\rho_R)$ & \eqref{eq:coset}\\
$[u,v],\ B_{b,c}$ & Polar forms of $uv$ and $Q_{b,c}(x)=\Tr(bx^3+cx^5)$ & \eqref{eq:bracket}, \eqref{eq:basepolar}\\
$S,\ T,\ K$ & $S=\pi(\B)$, $T=\pi(C)$ and quotient $K=T/S\simeq C/\B$ & \eqref{eq:quotient}\\
$C_R,\ \tau(f)$ & $C_R=\{f\in C:\pi(f)=R\}$ and $\tau(f)=\pi(f)+S\in K$ & Sec.~\ref{subsec:cosets}\\
$R_a,\ E_a$ & For extremal $C$ and $0\ne a\in K$, the rank-two form in $a$ and $E_a=\im\rho_{R_a}$ & Def.~\ref{def:extreme}\\
$\Delta(a,b)$ & $R_a+R_b+R_{a+b}\in S$, with $R_0=0$ & \eqref{eq:defect}\\
$U_C,\ s_C$ & $U_C=\Span{R_a:a\ne0}\le T$ and $s_C=\dim U_C$ & Lemma~\ref{lem:H}\\
$P_C,\ p_C$ & $P_C=\sum_{a\ne0} E_a\le V^*$ and $p_C=\dim P_C$ & Lemma~\ref{lem:H}\\
\addlinespace[3pt]
\multicolumn{3}{@{}l}{\textbf{Frequencies and moments for extremal codes}}\\
$F,\ h$ & $F=A_{q/4}(C)=A_{3q/4}(C)=4(L-1)$ and $h=2^{(m-1)/2}$ & \eqref{eq:scales}\\
$X_0,\ X_j$ & $X_0=A_{q/2}(C)$ and $X_j=A_{q/2-jh}(C)=A_{q/2+jh}(C)$ for $j=1,2,4$ & Table~\ref{tab:dist}\\
$\mu_j(n),\ P_s$ & Central moment of $\mathrm{Bin}(n,1/2)$ and $P_s=X_1+4^sX_2+16^sX_4$, $s=1,2,3$ & \eqref{eq:moments}, \eqref{eq:ps}\\
\addlinespace[3pt]
\multicolumn{3}{@{}l}{\textbf{Three added generators and the computations at length 512}}\\
$\lambda(C),\ J(C)$ & Counts of additive lines and unordered pairs of disjoint minimum supports ($t=3$) & \eqref{eq:J}\\
$n_j$ & Number of unordered triples with $\dim(E_a+E_b+E_c)=j$ for $\lambda=0$, $j=4,5,6$ & Thm.~\ref{thm:boundary}\\
$e_i,\ a[i]$ & Polynomial basis element $\theta^i$ and bit $i$ of $a$, starting at $i=0$ & \eqref{eq:field}, \eqref{eq:mask}\\
$\overline a,\ L_a$ & Field element $\sum_i a[i]\theta^i$ and linear function $x\mapsto\sum_i a[i]x_i$ & \eqref{eq:mask}\\
$\oplus$ & Direct sum for spaces, bitwise addition modulo two for integer labels & Def.~\ref{def:rep}, \eqref{eq:mask}\\
$P(u,v),\ D(u,v)$ & Product $L_uL_v$ and its polar form $[L_u,L_v]$ & \eqref{eq:three-products}\\
$G_j,\ R_j$ & Sum specified by the bits of $j$ and the rank-two form in $G_j+S$ for $1\le j\le7$ & \eqref{eq:three-products}, \eqref{eq:cert}\\
$M_1,\ M_2$ & Matrices of size $7\times36$ and $14\times9$ with ranks $s_C$ and $p_C$, respectively & App.~\ref{app:invariants}\\
\bottomrule
\end{tabular*}
\end{table}

\subsection{Codes, subcode supports, and equivalence}
We allow an arbitrary length $n$ here, since removing repeated coordinates in Section~\ref{sec:ghw} will lead to shorter codes.

\begin{definition}[Weights and duality~\cite{HuffmanPless2003,MacWilliamsSloane1977}]\label{def:code}
Let $C\le\F_2^n$ have dimension $k$. For $c=(c_i)_{i=1}^n$ and any set of words $Y\subseteq\F_2^n$, put
\[\supp(c)=\{\,i:c_i=1\,\},\quad \wt(c)=|\supp(c)|,\quad  A_w(Y)=\lvert\{\,c\in Y:\wt(c)=w\,\}\rvert,\quad W_C(z)=\sum_{w=0}^n A_w(C)\,z^w .\]
The minimum distance $d(C)$ is the least positive weight. The notation $[n,k,d]_2$ specifies the length, dimension and minimum distance. The dual $C^\perp$ consists of the vectors $y$ for which $\sum_i c_i y_i=0$ for every $c\in C$. The all-one word is $\one$. If $\one\in C$, addition of $\one$ gives $A_w(C)=A_{n-w}(C)$.
\end{definition}

Even when two codes have the same weight enumerator, the supports of their words may intersect differently. We therefore ask how few coordinates can support $r$ independent words and how many $r$-dimensional subcodes attain this minimum.

\begin{definition}[Generalized Hamming weights~\cite{Wei1991}]\label{def:ghw}
For $D\le C$, put $\supp(D)=\bigcup_{c\in D}\supp(c)$. For $1\le r\le k=\dim C$, let
\begin{equation}\label{eq:ghw}
 d_r(C)=\min_{\substack{D\le C\\\dim D=r}}\,|\supp(D)|,\qquad N_r(C)=\lvert\{\,D\le C:\dim D=r,\enspace |\supp(D)|=d_r(C)\,\}\rvert.
\end{equation}
Over $\F_2$, $d_1(C)=d(C)$ and $N_1(C)=A_{d(C)}(C)$. We write $H(C)$ for the span of the minimum-weight words.
\end{definition}
The following identity relates $|\supp(D)|$ to the weights of the individual words in $D$. In Section~\ref{sec:ghw} we use it to bound the support of any subcode containing a word outside $H(C)$.

\begin{lemma}[Support sum {\cite[Lemma~12]{GPP2009}}]\label{lem:support}
For a binary subcode $D$ of dimension $r\ge1$,
\begin{equation}\label{eq:support}
 2^{r-1}\,|\supp(D)|=\sum_{c\in D}\wt(c).
\end{equation}
\end{lemma}

For subcodes of $H(C)$, we simplify the calculation by grouping repeated coordinates together.

\begin{definition}[Equivalence and coordinate repetition~\cite{HuffmanPless2003}]\label{def:rep}
Two codes of length $n$ are permutation equivalent if a permutation of the $n$ coordinates carries one onto the other. A permutation preserving a code is an automorphism. Puncturing at a coordinate deletes that coordinate. Shortening first restricts to the words that vanish there, then deletes the coordinate. The direct sum $C'\oplus C''$ is the set of pairs of words on disjoint coordinate sets. We write $\operatorname{Rep}_b(C')$ for the code obtained by repeating each coordinate of $C'$ exactly $b$ times. This operation preserves subcode dimensions and multiplies every support size by $b$.
\end{definition}

Coordinate permutations preserve $W_C$, $d_r(C)$, $N_r(C)$, and $\dim H(C)$.
\subsection{Affine and quadratic functions}
The trace lets us express binary linear functions on $V$ in the field notation of~\eqref{eq:base}.

\begin{definition}[Trace and Reed--Muller codes~\cite{LidlNiederreiter1997,MacWilliamsSloane1977,Carlet2021}]\label{def:trace}
The absolute trace and the associated additive character are
\[\Tr(x)=\sum_{i=0}^{m-1}x^{2^i},\qquad \chi(x)=(-1)^{\Tr(x)} .\]
For $0\le j\le m$, the code $\RM(j,m)$ consists of the evaluations of Boolean functions on $V$ of algebraic degree at most $j$. The degree is that of the unique multilinear polynomial in binary coordinates representing the function. The constant and linear terms give the affine functions, whose evaluations form $\A=\RM(1,m)$. We call any function of degree at most two quadratic, allowing a linear part and a constant term.
\end{definition}

The first step in locating $\B$ within $\RM(2,m)$ is to identify its affine part.

\begin{lemma}[Trace pairing~\cite{LidlNiederreiter1997}]\label{lem:trace}
The trace is linear and invariant under squaring. Every element of $V^*$ has the form $x\mapsto \Tr(ax)$ for a unique $a\in V$. For $z\in V$,
\[\sum_{a\in V}\chi(az)=\begin{cases}q,&z=0,\\0,&z\ne0.\end{cases}\]
\end{lemma}

Thus setting $b=c=0$ in~\eqref{eq:base} gives exactly $\A$. Every code in~\eqref{eq:interval} is therefore a union of cosets $f+\A$. To describe a coset independently of the choice of $f$, we use its polar form.

\begin{definition}[Polar form and rank~\cite{DG1975,Goethals1976,Carlet2021}]\label{def:polar}
Let $\Alt(V)$ be the space of bilinear maps $R:V\times V\to\F_2$ satisfying $R(x,x)=0$ for all $x$. Each such $R$ is symmetric, since expansion of $R(x+y,x+y)$ gives $R(x,y)+R(y,x)=0$. Write
\[ \rho_R\colon V\longrightarrow V^*,\quad x\longmapsto R(x,\cdot),\qquad\quad \rad R=\ker\rho_R,\quad \rank R=\dim\im\rho_R.\]
For $f\in\RM(2,m)$ its polar form is
\begin{equation}\label{eq:polar}
 \pi(f)(x,y)=f(x+y)+f(x)+f(y)+f(0).
\end{equation}
We take the rank of $f$ to be $\rank\pi(f)$, which is unchanged by adding an affine function. For $u,v\in V^*$ put
\begin{equation}\label{eq:bracket}
[u,v](x,y)=u(x)v(y)+u(y)v(x).
\end{equation}
For the pointwise product $uv$ we have $\pi(uv)=[u,v]$.
\end{definition}
Polarization gives a bijection between affine cosets in $\RM(2,m)$ and alternating forms. At rank two, the image $\im\rho_R$ alone determines the form $R$.

\begin{lemma}[Polarization and rank two~\cite{DG1975,Goethals1976}]\label{lem:polar}
The map $\pi:\RM(2,m)\to\Alt(V)$ is onto with kernel $\A$. The rank of an alternating form is even. A form $R$ has rank two precisely when $R=[u,v]$ with $u,v$ independent. Then $\im\rho_R=\Span{u,v}$. The map $R\mapsto\im\rho_R$ is a bijection from the rank-two forms to the two-dimensional subspaces of $V^*$.
\end{lemma}
Under the identification $\bigwedge^2 V^*\simeq\Alt(V)$, the exterior product $u\wedge v$ corresponds to $[u,v]$. The criterion for decomposability of a sum can therefore be expressed in terms of the two image planes.
\begin{lemma}[Sums of rank-two forms {\cite[Lemma~3]{GPP2009}}]\label{lem:meet}
For distinct rank-two forms $R,R'$, the rank of $R+R'$ is two if their image planes intersect in a line, and four if the planes intersect trivially.
\end{lemma}

In a linear space whose nonzero forms all have rank two, Lemma~\ref{lem:meet} forces the image planes to meet pairwise in lines. The structure theorem of Ghorpade, Patil, and Pillai classifies all such spaces.
\begin{theorem}[Spaces of rank-two forms {\cite[Lemma~5 and Theorem~6]{GPP2009}}]\label{thm:class}
Let $U\le\Alt(V)$ have dimension $t\ge1$, and suppose all its nonzero members have rank two. One of the following descriptions applies.
\begin{enumerate}
\item[\rm (I)] There are independent $u_0,u_1,\ldots,u_t\in V^*$ such that
\[U=\Span{\,[u_0,u_i]:1\le i\le t\,}.\]
\item[\rm (II)] We have $t=3$ and there are independent $u_1,u_2,u_3\in V^*$ such that
\[U=\Span{\,[u_1,u_2],\,[u_1,u_3],\,[u_2,u_3]\,}.\]
\end{enumerate}
Conversely each displayed space has the stated rank property. For $t=3$ the descriptions are mutually exclusive.
\end{theorem}

\begin{remark}
To apply Theorem~\ref{thm:class} to rank-two representatives, we must first check that they form a linear space together with zero. For instance, if $u_1,\ldots,u_4$ are independent, then $[u_1,u_2]$ and $[u_3,u_4]$ each have rank two, but their sum has rank four. We return to this issue in Section~\ref{sec:extreme}.
\end{remark}

\subsection{Walsh sums and affine cosets}
We now pass from the geometry of the polar forms to the weights of the words in $f+\A$. The Walsh transform records how the weight of $f$ changes when we add a linear function.

\begin{definition}[Walsh transform~\cite{Carlet2021}]
For a Boolean function $f$ and $a\in V$ define
\[\widehat f(a)=\sum_{x\in V}(-1)^{f(x)+\Tr(ax)}.\]
The weights of the two complementary words associated with $a$ are given by
\begin{equation}\label{eq:walshweight}
 \wt\bigl(f+\Tr(a\,\cdot)+e\bigr)=\frac{q-(-1)^e\,\widehat f(a)}2,\qquad e\in\F_2.
\end{equation}
\end{definition}

By Lemma~\ref{lem:trace}, each word in $f+\A$ occurs for exactly one pair $(a,e)$ in~\eqref{eq:walshweight}. For quadratic $f$, the weight distribution depends only on the rank of $\pi(f)$.

\begin{lemma}[Weight distribution of a quadratic coset {\cite[Appendix I, pp.~388--389]{Kasami1971}, \cite[Lemma~2]{Luo2009}}]\label{lem:coset}
Let $f\in\RM(2,m)$ and put $\nu=\rank\pi(f)$. The weight distribution of $f+\A$ is
\begin{equation}\label{eq:coset}
\begin{array}{c|c}
 \text{weight}&\text{multiplicity at each listed weight}\\ \hline
 q/2-2^{m-1-\nu/2},\quad q/2+2^{m-1-\nu/2}&2^\nu\\
 q/2&2q-2^{\nu+1}.
\end{array}
\end{equation}
\end{lemma}

In~\cite[Lemma~2]{Luo2009}, the matrix $H+H^{\mathsf T}$ represents $\pi(f)$. Applying that lemma to $f+f(0)$ over $\F_2$ shows that exactly $2^\nu$ coefficients $\widehat f(a)$ are nonzero, all of magnitude $2^{m-\nu/2}$, since adding a constant only affects the sign. In~\eqref{eq:walshweight}, each contributes once to each off-center weight, whereas a zero coefficient contributes twice to weight $q/2$.

For $R=\pi(f)=[u,v]$ of rank two, the four words of weight $q/4$ in~\eqref{eq:coset} have a useful geometric description. By~\eqref{eq:bracket}, $\pi(uv)=R$, so $f+uv\in\ker\pi=\A$. Since $(u+\alpha)(v+\beta)+uv=\beta u+\alpha v+\alpha\beta$ is affine, the coset $f+\A$ contains the four products
\begin{equation}\label{eq:minforms}
 (u+\alpha)(v+\beta),\qquad \alpha,\beta\in\F_2.
\end{equation}
The support of each product is the fiber of $x\mapsto(u(x),v(x))$ over $(1+\alpha,1+\beta)$. Independence of $u,v$ makes this map onto, with kernel of size $2^{m-2}=q/4$. The four fibers are therefore distinct and have size $q/4$. Since~\eqref{eq:coset} gives exactly $2^2=4$ words of this weight, the list is complete. In Section~\ref{sec:extreme} we use these partitions to count disjoint pairs of minimum-weight supports.

\subsection{The BCH trace code}
To count the words of weight $q/4$ introduced by enlarging $\B$, we first need the ranks of the polar forms already present in $\B$. We fix the parity convention for the underlying BCH code.

\begin{definition}[Primitive BCH code and extension~\cite{HuffmanPless2003,MacWilliamsSloane1977}]
Fix a primitive element $\gamma$ of $\F_q$. Identify a vector $(y_{\gamma^j})_{j=0}^{q-2}$ with its polynomial $\sum_{j=0}^{q-2}y_{\gamma^j} Z^j$ modulo $Z^{q-1}-1$. A binary cyclic code is a linear code closed under multiplication by $Z$ in this quotient. The primitive narrow-sense binary BCH code of designed distance $\delta$ consists of the vectors whose polynomials vanish at $\gamma^i$ for $1\le i\le\delta-1$. Parity extension appends to each word the sum of its coordinates.
\end{definition}
We label the original positions by $1,\gamma,\ldots,\gamma^{q-2}$ and the parity position by $0$. Multiplication by $\gamma$ on $V$ then induces a cyclic shift on the nonzero positions and fixes $0$. This permutation preserves both an extended cyclic code and its dual.

For designed distance seven, the zeros $\gamma,\gamma^3,\gamma^5$ supply the remaining required zeros by squaring. Of the three corresponding trace terms in~\eqref{eq:base}, only those with exponents $3$ and $5$ contribute to the polar form.
\begin{proposition}[Trace representation and polar ranks {\cite{Delsarte1975,KasamiLinPeterson1968}, \cite[Eq.~(2) and Lemma~3]{Luo2009}}]\label{prop:base}
For $b,c\in V$ let
\[Q_{b,c}(x)=\Tr(bx^3+cx^5),\qquad B_{b,c}=\pi(Q_{b,c}),\qquad S=\{\,B_{b,c}:b,c\in V\,\}.\]
The code $\B$ of~\eqref{eq:base} satisfies $\A\subseteq\B\subseteq\RM(2,m)$ and $\pi(\B)=S$, with $\dim S=2m$ and $\dim\B=3m+1$. For $(b,c)\ne(0,0)$ the rank of $B_{b,c}$ is $m-3$ or $m-1$. The dual of $\B$ is the parity extension of the primitive narrow-sense binary BCH code of designed distance seven.
\end{proposition}

The affine terms in~\eqref{eq:base} run through $\A$, so $\pi(\B)=S$. For the computations in Appendix~\ref{app:cert}, we need the explicit polar form. By~\eqref{eq:polar} and the invariance of the trace under squaring,
\begin{equation}
 B_{b,c}(x,z)=\Tr\bigl(b(x^2z+xz^2)+c(x^4z+xz^4)\bigr)=\Tr\bigl(x\,((bz)^{2^{m-1}}+bz^2+(cz)^{2^{m-2}}+cz^4)\bigr).
 \label{eq:basepolar}
\end{equation}
By nondegeneracy of the trace pairing, $z\in\rad B_{b,c}$ precisely when the coefficient of $x$ in the last trace vanishes. Raising that coefficient to the fourth power gives
\begin{equation}\label{eq:radical}
 c^4z^{16}+b^4z^8+b^2z^2+cz=0 .
\end{equation}
This is~\cite[Eq.~(7)]{Luo2009} with $k=1$ and $(\alpha,\beta)=(c,b)$. For $(b,c)\ne(0,0)$, the polynomial in~\eqref{eq:radical} is nonzero of degree at most $16$, even when $c=0$. Thus the radical has dimension at most four. Since $m$ is odd and the rank is even by Lemma~\ref{lem:polar}, the radical has dimension one or three. Both ranks occur by~\cite[Eq.~(12)]{Luo2009} with $n=m$ and $d=1$. In particular, $(b,c)\mapsto B_{b,c}$ is injective. Hence $\dim S=2m$ and $\dim\B=\dim S+\dim\A=3m+1$.

By Lemma~\ref{lem:trace}, $y=(y_x)_{x\in V}$ belongs to $\B^\perp$ exactly when $\sum_{x\in V}y_x=0$ and $\sum_{x\in V}y_x\,x^i=0$ for $i=1,3,5$. The first equation fixes the parity coordinate. The other three say that the polynomial of the punctured word vanishes at $\gamma,\gamma^3,\gamma^5$, which gives the stated BCH code.

\subsection{Binary projective lines and subspace counts}
Since $m-3\ge6$, no rank-two form lies in $S$. To study how rank-two representatives of distinct cosets add, we view the nonzero elements of $\pi(C)/S$ as projective points.

\begin{definition}[Binary projective space~\cite{GPP2009,MacWilliamsSloane1977}]\label{def:projective}
The points of the projective space of a binary vector space $W$ are its one-dimensional subspaces. Each point is identified with its unique nonzero vector. A projective line is the set of points of a two-dimensional subspace, hence is $\{a,b,a+b\}$ for distinct nonzero $a,b$. The projective space of a three-dimensional binary space is the Fano plane.
\end{definition}
If we choose a representative $R_a\in a$ for each nonzero coset $a\in \pi(C)/S$, then additivity on the line $\{a,b,a+b\}$ means that $R_a+R_b=R_{a+b}$. Section~\ref{sec:extreme} counts the lines on which this relation holds.

To count all lines, it suffices to count two-dimensional subspaces. We give the formula for arbitrary dimension $r$ because we will also use it to count subcodes in Section~\ref{sec:ghw}.
\begin{lemma}[Subspace count~\cite{MacWilliamsSloane1977,GPP2009}]\label{lem:binomial}
The number of $r$-dimensional subspaces of $\F_2^t$ for $1\le r\le t$ is the binary Gaussian coefficient
\begin{equation}\label{eq:gauss}
 \binomtwo{t}{r}=\prod_{i=0}^{r-1}\frac{2^t-2^i}{2^r-2^i}.
\end{equation}
\end{lemma}

When $t=3$, $\pi(C)/S$ has dimension three by~\eqref{eq:quotient}, so there are $\binomtwo{3}{2}=7$ lines on which to test additivity.
Section~\ref{sec:examples} uses a polynomial basis of $\F_{512}$. Appendix~\ref{app:cert} uses the following factorization to verify the irreducibility of the defining polynomial.
\begin{lemma}[Finite-field factorization~\cite{LidlNiederreiter1997}]\label{lem:polyd}
For every integer $d\ge1$, $X^{2^d}-X$ is the product, without repetitions, of the monic irreducible binary polynomials whose degrees divide $d$.
\end{lemma}

\subsection{Weight moments}
Lemma~\ref{lem:coset} gives the weight distribution of each affine coset once its polar rank is known. To sum these distributions over $C$, we would need to count the forms of each rank in $\pi(C)$. For extremal codes, the Pless power moment identities let us bypass this count by relating the weight frequencies to the dual distance.

Since $\one\in C$ for every code in~\eqref{eq:interval}, the weights $w$ and $q-w$ have equal multiplicities. Centering the moments at $q/2$ lets us treat each such pair as a single unknown.
\begin{lemma}[Central moment form of the Pless identities~\cite{Pless1963,HuffmanPless2003}]\label{lem:moments}
If $C$ is a binary linear code of length $n$ and size $M$ with $d(C^\perp)\ge8$, then
\begin{equation}\label{eq:moments}
 \sum_{w=0}^n A_w(C)\,(w-n/2)^j=M\mu_j(n)\qquad (0\le j\le7),
\end{equation}
where $\mu_j(n)=\E[(Z-n/2)^j]$ for $Z$ binomial with parameters $n$ and $1/2$. In particular
\begin{equation}\label{eq:mus}
 \mu_2(n)=\frac n4,\qquad \mu_4(n)=\frac{3n^2-2n}{16},\qquad
 \mu_6(n)=\frac{15n^3-30n^2+16n}{64}.
\end{equation}
\end{lemma}

For an extremal code, the rank restrictions and the known multiplicity at $q/4$ leave three unknown frequencies below $q/2$. Section~\ref{sec:dist} uses the moments in~\eqref{eq:mus} to determine them. We first verify the dual distance hypothesis for every code in~\eqref{eq:interval}.

\section{Construction and Basic Parameters}\label{sec:basic}
The moment identities of Lemma~\ref{lem:moments} require a lower bound on the dual distance. We first show that the two inclusions in~\eqref{eq:interval} determine this distance exactly. We then use polarization to count the words of weight $q/4$ introduced by passing from $\B$ to $C$. Throughout this section $q=2^m$ with $m\ge9$ odd, and $t=\dim C-\dim\B$. We allow $t=0$ until Definition~\ref{def:extreme}.

\subsection{Dual distance throughout the interval}

Taking duals reverses the inclusions, so $\RM(2,m)^\perp\subseteq C^\perp\subseteq\B^\perp$. The right inclusion restricts the supports of dual words. The left one supplies a word meeting the resulting bound through any prescribed coordinate.
\begin{theorem}[Dimension and dual distance]\label{thm:dual}
Every binary linear code $C$ in~\eqref{eq:interval} has dimension $3m+1+t$ and
\[d(C^\perp)=8.\]
Every coordinate lies in the support of a word of weight eight in $C^\perp$.
\end{theorem}
\begin{proof}
By Proposition~\ref{prop:base} and the definition of $t$ in~\eqref{eq:interval}, we have
\[\dim C=\dim\B+\dim(C/\B)=3m+1+t.\]
We first prove that $d(C^\perp)\ge8$. Let $y=(y_x)_{x\in V}$ be an arbitrary nonzero codeword of $C^\perp$. For convenience, put $\Omega=\supp(y)$ and $s=|\Omega|$. Since $\B\subseteq C$, it follows from~\eqref{eq:base} that
\[0=\sum_{x\in V}y_x\,\bigl(e+\Tr(ax+bx^3+cx^5)\bigr)=se+\Tr\Bigl(a\sum_{x\in \Omega}x+b\sum_{x\in \Omega}x^3+c\sum_{x\in \Omega}x^5\Bigr)\]
for every $e\in\F_2$ and $a,b,c\in V$. Taking $e=1$ and $a=b=c=0$, we know that $s$ is even. Next, take $e=0$ and let only one of $a,b,c$ vary at a time. For each $j\in\{1,3,5\}$ we obtain
\[0=\sum_{x\in \Omega}\Tr(\alpha x^j)=\Tr\Bigl(\alpha\sum_{x\in \Omega}x^j\Bigr)\qquad(\alpha\in V).\]
By the nondegeneracy of the trace pairing in Lemma~\ref{lem:trace}, the coefficient of $\alpha$ inside the trace is zero. Consequently,
\begin{equation*}
 |\Omega|\equiv 0\pmod 2,\qquad \sum_{x\in \Omega}x=\sum_{x\in \Omega}x^3=\sum_{x\in \Omega}x^5=0.
\end{equation*}
Since the characteristic of $\F_q$ is two, we further have
\[\sum_{x\in \Omega}x^2=\Bigl(\sum_{x\in \Omega}x\Bigr)^2=0,\qquad \sum_{x\in \Omega}x^4=\Bigl(\sum_{x\in \Omega}x^2\Bigr)^2=0.\]
These computations also apply when $0\in \Omega$, since that point contributes zero to each sum of positive powers. The constant monomial takes the value one at every point, including $0$. Its sum over $\Omega$ is zero by the evenness of $s$. Thus the sums of all the monomials of degrees $0,1,\ldots,5$ vanish on $\Omega$.

Suppose that $s<8$. Then $1\le s\le6$, since $y\ne0$ and $s$ is even. Write $\Omega=\{x_1,\ldots,x_s\}$. The exponents $0,1,\ldots,s-1$ are among the six exponents considered above. Writing the corresponding $s$ sums in matrix form, we get
\[\begin{pmatrix}
 1&1&\cdots&1\\
 x_1&x_2&\cdots&x_s\\
 \vdots&\vdots&&\vdots\\
 x_1^{s-1}&x_2^{s-1}&\cdots&x_s^{s-1}
 \end{pmatrix}\,
 \begin{pmatrix}1\\1\\\vdots\\1\end{pmatrix}=0.\]
As the $x_i$ are distinct, the determinant of this Vandermonde matrix is $\prod_{1\le j<k\le s}(x_k-x_j)\ne0$. This contradicts the fact that the column of ones is nonzero. Hence $\wt(y)\ge8$ for every nonzero $y\in C^\perp$.

It remains to show that the bound is attained through each coordinate. Following the affine subspace construction in~\cite{BermanShanyTamo2024}, fix an arbitrary $x_0\in V$, take three linearly independent vectors $v_1,v_2,v_3\in V$, and put
\[P=\{\,x_0+y_1v_1+y_2v_2+y_3v_3:y_1,y_2,y_3\in\F_2\,\}.\]
Then $x_0\in P$ and $|P|=8$. Let $f\in C$. Since $C\subseteq\RM(2,m)$, replacing $x$ by $x_0+\sum_{i=1}^3 y_i v_i$ in $f(x)$ and using $y_i^2=y_i$ gives a multilinear polynomial in $y_1,y_2,y_3$ of degree at most two. A monomial of degree $j$ in this polynomial is one at exactly $2^{3-j}$ points. For $j=0,1,2$ these numbers are $8,4,2$, respectively, and each is even. Hence
\[\sum_{x\in P}f(x)=\sum_{\mkern-20mu (y_1,y_2,y_3)\in\F_2^3\mkern-20mu}f(x_0+y_1v_1+y_2v_2+y_3v_3)=0.\]
It follows that the indicator of $P$ belongs to $C^\perp$. This word has weight eight and its support contains the prescribed coordinate $x_0$. Combining the two bounds gives $d(C^\perp)=8$. This completes the proof of Theorem~\ref{thm:dual}.
\end{proof}

\subsection{Rank-two representatives and the multiplicity bound}\label{subsec:cosets}
The dual distance will enter the moment calculation in Section~\ref{sec:dist}. Before using those moments we need to count the contributions at $q/4$ and $3q/4$. The relevant distinction is between varying an affine term and varying an arbitrary word of $\B$.

Recall that $S=\pi(\B)$ and put $T=\pi(C)$ and $K=T/S$. An element $a$ of $K$ is a coset $R+S$ of alternating forms in $T$. We call each $R\in a$ a representative of $a$. Since $\ker\pi=\A\subseteq\B$, the map
\begin{equation}\label{eq:quotient}
 C/\B\longrightarrow K,\qquad f+\B\longmapsto \pi(f)+S
\end{equation}
is an isomorphism. Indeed, if $f'=f+g$ for $g\in\B$, then $\pi(f')=\pi(f)+\pi(g)$ with $\pi(g)\in S$, so the map is well defined. It is linear by~\eqref{eq:polar}. For injectivity, if $\pi(f)\in S$, then $\pi(f)=\pi(g)$ for some $g\in\B$. Thus $f+g\in\A\subseteq\B$ and $f\in\B$. Surjectivity follows from the definition of $T$. Thus $\dim K=t$. We use $a\in K$ to index the corresponding coset of $\B$ in $C$. To describe the two quotients explicitly, define
\[C_R=\{\,f\in C:\pi(f)=R\,\}\quad(R\in T),\qquad\tau\colon C\longrightarrow K,\quad \tau(f)=\pi(f)+S .\]
If $f_R\in C_R$, then $C_R=f_R+\A$ by Lemma~\ref{lem:polar}. The larger fibers are determined by $\ker\tau=\B$ by~\eqref{eq:quotient}. Thus for $a=\tau(f)$ we have the disjoint union
\[f+\B=\tau^{-1}(a)=\bigsqcup_{R\in a} C_R .\]
The union has $|S|=2^{2m}=q^2$ parts by Proposition~\ref{prop:base}. We can now apply the weight formula to each part and then count how many parts in a given coset contribute at $q/4$.

\begin{theorem}[Bound for the number of words of weight $q/4$]\label{thm:bound}
For every code $C$ in~\eqref{eq:interval},
\begin{equation}\label{eq:bound}
 A_{q/4}(C)\le 4(2^t-1).
\end{equation}
Each nonzero coset $a\in K$ contains at most one form of rank two. Equality in~\eqref{eq:bound} holds if and only if every such $a$ contains a rank-two form $R_a$. When equality holds and $t\ge1$, the minimum distance of $C$ is $q/4$.
\end{theorem}
\begin{proof}
We first determine the number of codewords of weight $q/4$ in $C_R$ for a given $R\in T$. Put $\nu=\rank R$. According to Lemma~\ref{lem:coset}, the only weight in~\eqref{eq:coset} which can be equal to $q/4$ is the smaller of the two weights different from $q/2$. Moreover,
\[\frac q2-2^{m-1-\nu/2}=\frac q4\quad\Longleftrightarrow\quad 2^{m-1-\nu/2}=2^{m-2}\quad\Longleftrightarrow\quad \nu=2.\]
When $\nu=2$, the multiplicity of this weight is $2^\nu=4$. Thus $C_R$ contributes four such words if $\rank R=2$, and contributes none otherwise.

Next, fix $a\in K$ and consider the disjoint union of the $C_R$ with $R\in a$. If $a=0$, then $a=S$, and Proposition~\ref{prop:base} gives $\rank R\ge m-3\ge6$ for every nonzero $R\in S$. Hence there is no word of weight $q/4$ in $\B$. Suppose that $a\ne0$ and that there are two distinct rank-two forms $R,R'\in a$. Since $R+S=R'+S$, we have $0\ne R+R'\in S$. On the other hand, for every $x\in V$,
$\rho_{R+R'}(x)=\rho_R(x)+\rho_{R'}(x)$. It follows that
\[\im\rho_{R+R'}\subseteq\im\rho_R+\im\rho_{R'},\qquad\rank(R+R')\le\rank R+\rank R'=4.\]
This contradicts $\rank(R+R')\ge m-3$. Therefore at most one of the affine cosets in $\tau^{-1}(a)$ contributes words of weight $q/4$.

Summing over the disjoint affine cosets, we obtain
\begin{align*}
 A_{q/4}(C)=\sum_{a\in K}\,\sum_{R\in a} A_{q/4}(C_R)=4\,\lvert\{\,a\in K\setminus\{0\}:a\text{ contains a form of rank two}\,\}\rvert
 \le4(|K|-1)=4(2^t-1).
\end{align*}
If equality holds, every nonzero $a$ must contribute four words and hence contains a rank-two form. Conversely, if every nonzero $a$ contains such a form, the preceding count gives equality. For $t=0$ the set of nonzero indices is empty and both sides of~\eqref{eq:bound} are zero.

Finally, rank zero gives the weights $0,q/2,q$. For any positive rank $\nu$, Lemma~\ref{lem:polar} gives $\nu\ge2$, whence $q/2-2^{m-1-\nu/2}\ge q/4$. At equality with $t\ge1$ we have $4(2^t-1)>0$, so this lower bound is attained. Hence $d(C)=q/4$, as desired.
\end{proof}

The case of interest is a proper enlargement of $\B$. At equality the uniqueness just proved lets us refer to the rank-two form attached to a coset without choosing a basis of $C/\B$.

\begin{definition}[Extremal supercode]\label{def:extreme}
In the rest of the paper $t\ge1$ unless otherwise stated. A code in~\eqref{eq:interval} attaining~\eqref{eq:bound} is called an extremal supercode of $\B$ in $\RM(2,m)$. For such a code set $R_0=0$ and denote the unique rank-two representative of $a\in K\setminus\{0\}$ by $R_a$. We make no additivity assumption on the function $a\mapsto R_a$.

We also write $E_a=\im\rho_{R_a}$ for $a\ne0$. If $u_a,v_a$ form a basis of $E_a$, then $R_a=[u_a,v_a]$ by Lemma~\ref{lem:polar}. The minimum words over $a$, meaning the minimum words in $\tau^{-1}(a)$, are exactly the four functions $(u_a+\alpha)(v_a+\beta)$ of~\eqref{eq:minforms}, where $\alpha,\beta\in\F_2$.
\end{definition}

\subsection{Two constructions}
One way to ensure equality is to choose $t$ products whose polar forms span a $t$-dimensional space with every nonzero member of rank two. Such a space meets $S$ only in zero. The two descriptions in Theorem~\ref{thm:class} suggest the following choices.

For $1\le t\le m-1$ choose independent $\ell_0,\ldots,\ell_t\in V^*$. The first construction uses products with one common linear factor,
\begin{equation}\label{eq:typeI}
 C_{\mathrm{I}}(t)=\B+\Span{\,\ell_0\ell_i:1\le i\le t\,}.
\end{equation}
For the second construction take three independent elements $\ell_1,\ell_2,\ell_3\in V^*$ and put
\begin{equation}\label{eq:typeII}
 \CaseB=\B+\Span{\ell_1\ell_2,\,\ell_1\ell_3,\,\ell_2\ell_3}.
\end{equation}
We call~\eqref{eq:typeI} and~\eqref{eq:typeII} constructions of type (I) and type (II), respectively. We abbreviate $C_{\mathrm{I}}(3)$ to $\CaseA$. Thus a typical coordinate of a word of $\CaseA$ equals
\[e+\Tr(ax+bx^3+cx^5)+\ell_0(x) \,\bigl(\alpha_1\ell_1(x)+\alpha_2\ell_2(x)+\alpha_3\ell_3(x)\bigr)\]
with $\alpha_1,\alpha_2,\alpha_3,e\in\F_2$ and $a,b,c\in V$. In~\eqref{eq:typeII} the last term is replaced by an arbitrary linear combination of the three displayed products evaluated at $x$. All choices of independent functions are allowed. We retain the original field coordinates in $\B$ when making any such choice.

For each construction we must check independence modulo $\B$ as well as the ranks of the new forms. A single calculation for all nonzero combinations proves both properties.

\begin{proposition}[Parameters of the two constructions]\label{prop:construct}
For $1\le t\le m-1$ the code $C_{\mathrm{I}}(t)$ is extremal with parameters $[q,3m+1+t,q/4]_2$. The code $\CaseB$ is extremal with parameters $[q,3m+4,q/4]_2$. In particular,
\[A_{q/4}(\CaseA)=A_{q/4}(\CaseB)=28,\qquad d(\CaseA^\perp)=d(\CaseB^\perp)=8 .\]
\end{proposition}
\begin{proof}
We first verify that the products in each construction are linearly independent modulo $\B$. In doing so we will also determine a representative for each nonzero coset in~\eqref{eq:quotient}.

\emph{Case 1. The code $C_{\mathrm{I}}(t)$ in~\eqref{eq:typeI}.}
For any $\alpha=(\alpha_1,\ldots,\alpha_t)\in\F_2^t$, put
\[v_\alpha=\sum_{i=1}^t\alpha_i\,\ell_i,\qquad f_\alpha=\sum_{i=1}^t\alpha_i\,\ell_0\ell_i=\ell_0v_\alpha .\]
Assume that $\alpha\ne0$. The linear independence of $\ell_0,\ldots,\ell_t$ implies that $v_\alpha\ne0$ and $v_\alpha\notin\Span{\ell_0}$. By~\eqref{eq:bracket} and Lemma~\ref{lem:polar}, we have
\[\pi(f_\alpha)=[\ell_0,v_\alpha],\qquad \im\rho_{\pi(f_\alpha)}=\Span{\ell_0,v_\alpha},\qquad \rank\pi(f_\alpha)=2.\]
If $f_\alpha\in\B$, then $\pi(f_\alpha)\in S$, which contradicts Proposition~\ref{prop:base} since $m-3\ge6$. Thus the linear map $\alpha\mapsto f_\alpha+\B$ from $\F_2^t$ onto $C_{\mathrm{I}}(t)/\B$ has zero kernel. In particular the increment is $t$, and the $2^t-1$ nonzero cosets have the rank-two representatives $[\ell_0,v_\alpha]$ with $\alpha\ne0$. It follows from Theorem~\ref{thm:bound} that $C_{\mathrm{I}}(t)$ is extremal and has minimum distance $q/4$. Its dimension is $3m+1+t$.

\emph{Case 2. The code $\CaseB$ in~\eqref{eq:typeII}.}
Extend $\ell_1,\ell_2,\ell_3$ to a basis of $V^*$ and take the dual basis of $V$. For $\alpha=(\alpha_{12},\alpha_{13},\alpha_{23})\in\F_2^3$ let
\[f_\alpha=\alpha_{12}\,\ell_1\ell_2+\alpha_{13}\,\ell_1\ell_3+\alpha_{23}\,\ell_2\ell_3 .\]
By linearity of $\pi$, the matrix of $\pi(f_\alpha)$ has leading block
\[\begin{pmatrix}
  0&\alpha_{12}&\alpha_{13}\\
  \alpha_{12}&0&\alpha_{23}\\
  \alpha_{13}&\alpha_{23}&0
 \end{pmatrix}\]
and all its other entries are zero. For $\alpha\ne0$, at least one of the three distinct upper triangular entries is nonzero. Hence
$0<\rank\pi(f_\alpha)\le3$. As the rank of an alternating form is even, it must be two. Again Proposition~\ref{prop:base} implies $\pi(f_\alpha)\notin S$, and consequently $f_\alpha\notin\B$ for every $\alpha\ne0$. Thus the three products are independent modulo $\B$, and each of the seven nonzero cosets has a rank-two representative. By Theorem~\ref{thm:bound}, $\CaseB$ is extremal with parameters $[q,3m+4,q/4]_2$.

Both codes contain $\B$ and are contained in $\RM(2,m)$, since all the added products have degree two. Applying Theorem~\ref{thm:dual} to the two codes and taking $t=3$ in Case~1, we obtain
\[d(\CaseA^\perp)=d(\CaseB^\perp)=8,\qquad A_{q/4}(\CaseA)=A_{q/4}(\CaseB)=4(2^3-1)=28.\]
This completes the proof of Proposition~\ref{prop:construct}.
\end{proof}
For $t=3$, the two constructions agree on the number of minimum words. We have yet to determine their other multiplicities. The next section shows that equality in~\eqref{eq:bound} fixes all of them, even if the representatives do not form a subspace.

\section{Explicit Weight Distributions}\label{sec:dist}
Fix an extremal code $C$ with $t\ge1$. The bound in Theorem~\ref{thm:bound} specifies one frequency. To find the others, we first restrict the possible deviations from $q/2$ and then use the dual distance from Theorem~\ref{thm:dual}. We use the following parameters for the distribution calculation.
\begin{equation}\label{eq:scales}
 L=2^t,\qquad M=|C|=2Lq^3,\qquad F=4(L-1),\qquad h=2^{(m-1)/2},\quad h^2=q/2.
\end{equation}
Here $L$ is the number of cosets of $\B$ in $C$, and $F$ is the frequency at each of the two weights $q/4$ and $3q/4$. Indeed, $M=2^{3m+1+t}$, and adding $\one\in\B$ interchanges the two weights. Since $m$ is odd, $h$ is an integer. It is the deviation from $q/2$ associated with the largest possible polar rank $m-1$.

\subsection{Possible ranks and weights}

Even if the representatives $R_a$ fail to add, every element of $T$ has a unique expression $R_a+B$ with $a\in K$ and $B\in S$. We can therefore bound the ranks one coset at a time.
\begin{lemma}[Polar ranks and the seven central weights]\label{lem:ranks}
For an extremal code $C$ with $T=\pi(C)$ and $L=2^t$, the possible ranks in $T$ are contained in $\{0,2,m-5,m-3,m-1\}$. The zero form occurs once, and there are $L-1$ forms of rank two. The only possible weights apart from $0,q,q/4,3q/4$ are
\begin{equation}\label{eq:seven}
 q/2,\qquad q/2\pm h,\qquad q/2\pm2h,\qquad q/2\pm4h .
\end{equation}
The seven displayed values are distinct and lie strictly between $q/4$ and $3q/4$.
\end{lemma}
\begin{proof}
Let $R$ be an arbitrary element of $T$. Put $a=R+S$ and $B=R+R_a$. Since $R+S=R_a+S$, we have $B\in S$ and $R=B+R_a$. For this fixed $a$, addition of $R_a$ gives a bijection between $S$ and the coset $a$. Hence $B$ is uniquely determined by $R$, even when $a\mapsto R_a$ is not linear. According to the value of $B$, we consider the following two cases.

\emph{Case 1. $B=0$.} In this case $R=R_a$. By Definition~\ref{def:extreme}, $R_0=0$ and $\rank R_a=2$ for every $a\ne0$. Since $|K|=L$, we obtain one zero form and $L-1$ distinct forms of rank two.

\emph{Case 2. $B\ne0$.} By Proposition~\ref{prop:base} and the subadditivity of rank,
\[m-3\le\rank B=\rank\bigl((B+R_a)+R_a\bigr)\le\rank(B+R_a)+\rank R_a.\]
It follows that $\rank R\ge m-3-2=m-5$. On the other hand, $\rank R$ is even by Lemma~\ref{lem:polar} and is at most $m$. Since $m$ is odd, we have
\[m-5\le\rank R\le m-1,\qquad \rank R\in\{m-5,m-3,m-1\}.\]
In particular, if $a=0$, then $R=B$ and the only possibilities are $m-3$ and $m-1$. As $m-5\ge4$, no form in Case~2 has rank zero or two. This proves the assertion concerning the ranks and the two stated multiplicities.

Next, we determine the corresponding weights. For $\nu=0$ and $\nu=2$, the deviations $2^{m-1-\nu/2}$ in~\eqref{eq:coset} are $q/2$ and $q/4$, respectively, which give the pairs $0,q$ and $q/4,3q/4$. For $\nu=m-1-2i$ with $i=0,1,2$, we have
\[2^{m-1-\nu/2}=2^{m-1-(m-1-2i)/2}=2^{(m-1)/2+i}=2^i\,h .\]
Thus the deviations for the three ranks $m-1,m-3,m-5$ are $h,2h,4h$, respectively. Including the weight $q/2$, we obtain~\eqref{eq:seven}.

Finally, since $m\ge9$, we have
\begin{equation}\label{eq:gap}
 \frac{4h}{q}=2^{(3-m)/2}\le\frac18,\qquad\frac q2-4h\ge\frac{3q}{8}>\frac q4 .
\end{equation}
Similarly, $q/2+4h\le5q/8<3q/4$. Now $0<h<2h<4h$, so the seven weights in~\eqref{eq:seven} are distinct and lie in the required interval. This completes the proof of Lemma~\ref{lem:ranks}.
\end{proof}

\subsection{Solving the moment equations}
Put $X_j=A_{q/2-jh}(C)=A_{q/2+jh}(C)$ for $j\in\{1,2,4\}$ and put $X_0=A_{q/2}(C)$. Symmetry follows from $\one\in C$. The index $j$ denotes the deviation in units of $h$. In particular $X_4$ counts the words of weight $q/2-4h$, while $F$ counts those of weight $q/4$. There are four unknown frequencies. The total size $M$ determines the central one once the other three are known. For the three remaining unknowns we use the even moments of orders two, four, and six. The odd centered moments vanish by symmetry.

\begin{theorem}[Distribution at equality]\label{thm:distribution}
Let $q=2^m$ with $m\ge9$ odd. Every extremal supercode in~\eqref{eq:interval} with increment $t\ge1$ has the weight distribution in Table~\ref{tab:dist}. All entries in that table are positive, so there are exactly ten nonzero weights.
\end{theorem}
\begin{table}[!ht]
\centering
\caption{Weight distribution of an extremal supercode. Each frequency applies to each listed weight separately.}\label{tab:dist}
\begin{tabular}{@{}ll@{}}
\toprule
Weight & Frequency\\
\midrule
$0,\ q$ & $1$\\
$q/4,\ 3q/4$ & $F=4(L-1)$\\
$q/2-4h,\ q/2+4h$ & $X_4=(L-1)q^2(q-8)/24576$\\
$q/2-2h,\ q/2+2h$ & $X_2=q\big((123L+5)q^2-(248L+136)q+256L\big)/6144$\\
$q/2-h,\ q/2+h$ & $X_1=q\big((161L-1)q^2+(64L+32)q-256L\big)/384$\\
$q/2$ & $X_0=2Lq^3-2-8(L-1)-2(X_1+X_2+X_4)$\\
\bottomrule
\end{tabular}
\end{table}

\begin{proof}
By extremality and symmetry, the weights $q/4$ and $3q/4$ each have frequency $F=4(L-1)$. Including the two constant words and the seven possible weights from Lemma~\ref{lem:ranks}, we obtain
\begin{equation}\label{eq:total}
 M=2+2F+2(X_1+X_2+X_4)+X_0.
\end{equation}
It therefore suffices to determine $X_1,X_2,X_4$.

By Theorem~\ref{thm:dual}, $d(C^\perp)=8$, so we can apply Lemma~\ref{lem:moments} with $j=2s$ for $s=1,2,3$. Each complementary pair $q/2\pm d$ of common frequency $A$ contributes $2Ad^{2s}$ to the sum in~\eqref{eq:moments}, while the central weight contributes zero. Thus
\begin{equation}\label{eq:raw}
 M\mu_{2s}(q)=2(q/2)^{2s}+2F(q/4)^{2s}+2h^{2s}\,\bigl(X_1+4^sX_2+16^sX_4\bigr).
\end{equation}
To remove the two known contributions and normalize the deviations by $h$, set
\begin{equation}\label{eq:ps}
 P_s=\frac{M\mu_{2s}(q)-2(q/2)^{2s}-2F(q/4)^{2s}}{2h^{2s}}.
\end{equation}
Equation~\eqref{eq:raw} now reads $X_1+4^sX_2+16^sX_4=P_s$. For $s=1,2,3$ this gives the system
\begin{equation}\label{eq:system}
 \begin{alignedat}{3}
 X_1 &{}+{}&  4X_2 &{}+{}&   16X_4 &= P_1,\\
 X_1 &{}+{}& 16X_2 &{}+{}&  256X_4 &= P_2,\\
 X_1 &{}+{}& 64X_2 &{}+{}& 4096X_4 &= P_3.
 \end{alignedat}
\end{equation}
Taking differences of consecutive equations eliminates $X_1$, leaving
\[12X_2+240X_4=P_2-P_1,\qquad 48X_2+3840X_4=P_3-P_2.\]
Subtracting four times the first of these equations from the second gives $2880X_4=P_3-5P_2+4P_1$. Back-substitution now yields the unique solution
\begin{equation}\label{eq:inverse}
 X_4=\frac{P_3-5P_2+4P_1}{2880},\qquad\quad
 X_2=\frac{-P_3+17P_2-16P_1}{144},\qquad\quad
 X_1=\frac{P_3-20P_2+64P_1}{45}.
\end{equation}

To evaluate $P_1,P_2,P_3$, we use the moments in~\eqref{eq:mus} and the parameters in~\eqref{eq:scales}. Since $h^2=q/2$, equation~\eqref{eq:ps} simplifies to
\begin{align*}
 P_1&=\frac{Lq^3}{2}-\frac q2-\frac{(L-1)q}{2}
      =\frac{L(q^3-q)}2,\\
 P_2&=\frac{Lq^2(3q-2)}4-\frac{q^2}4-\frac{(L-1)q^2}{16}
      =\frac{q^2(12Lq-9L-3)}{16},\\
 P_3&=\frac{L(15q^3-30q^2+16q)}8-\frac{q^3}8-\frac{(L-1)q^3}{128}
      =\frac{(239L-15)q^3-480Lq^2+256Lq}{128}.
\end{align*}
Clearing the common denominator $128$ in the numerators of~\eqref{eq:inverse} and collecting powers of $q$, we find
\begin{align*}
 128(P_3-5P_2+4P_1)&=15(L-1)q^3-120(L-1)q^2=15(L-1)q^2(q-8),\\
 128(-P_3+17P_2-16P_1)&=3q\bigl((123L+5)q^2-(248L+136)q+256L\bigr),\\
 128(P_3-20P_2+64P_1)&=15q\bigl((161L-1)q^2+(64L+32)q-256L\bigr).
\end{align*}
In particular,
\[X_4=\frac{15(L-1)q^2(q-8)}{128\cdot2880}=\frac{(L-1)q^2(q-8)}{24576}.\]
The other two identities yield the entries for $X_2$ and $X_1$ in Table~\ref{tab:dist}. Solving~\eqref{eq:total} for the central frequency, we obtain
\[X_0=2Lq^3-2-8(L-1)-2(X_1+X_2+X_4).\]

It remains to check positivity. Since $q\ge512$ and $L\ge2$, both $F$ and $X_4$ are positive. The inequalities
\[(123L+5)q>248L+136,\qquad (64L+32)q>256L\]
give $X_2>0$ and $X_1>0$, respectively. Also, $X_0\ge q-1$ since every nonzero linear function on $V$ belongs to $C$ and has weight $q/2$. By Lemma~\ref{lem:ranks}, the seven weights in~\eqref{eq:seven} are distinct and lie strictly between $q/4$ and $3q/4$. Together with $q/4$, $3q/4$ and $q$, they give exactly ten nonzero weights.
\end{proof}

The two constructions of Section~\ref{sec:basic} can now be compared at the same dimension. At $t=3$ the following specialization also covers any other code that reaches the bound, whether or not its representatives add.

\begin{corollary}[Three added generators]\label{cor:three}
For $t=3$ every code attaining $A_{q/4}(C)=28$ in~\eqref{eq:interval}, in particular $\CaseA$ and $\CaseB$, has
\begin{equation}\label{eq:three}
\begin{alignedat}{2}
 X_4&=\frac{7q^2(q-8)}{24576},&\qquad\quad
 X_2&=\frac{q(989q^2-2120q+2048)}{6144},\\
 X_1&=\frac{q(1287q^2+544q-2048)}{384},&\qquad\quad
 X_0&=16q^3-58-2(X_1+X_2+X_4).
\end{alignedat}
\end{equation}
\end{corollary}
\begin{proof}
Since $t=3$, we have $4(2^t-1)=28$. The hypothesis gives equality in~\eqref{eq:bound}, and Proposition~\ref{prop:construct} shows that both $\CaseA$ and $\CaseB$ satisfy this hypothesis. By~\eqref{eq:scales},
\[L=2^3=8,\qquad F=4(8-1)=28,\qquad M=2\cdot8q^3=16q^3.\]
Substituting $L=8$ into the expressions for $X_4,X_2,X_1$ in Table~\ref{tab:dist}, we obtain
\begin{alignat*}{2}
 X_4&=\frac{(8-1)q^2(q-8)}{24576},\\
 X_2&=\frac{q\bigl((123\cdot8+5)q^2-(248\cdot8+136)q+256\cdot8\bigr)}{6144}
     &{}&{}=\frac{q(989q^2-2120q+2048)}{6144},\\
 X_1&=\frac{q\bigl((161\cdot8-1)q^2+(64\cdot8+32)q-256\cdot8\bigr)}{384}
     &{}&{}=\frac{q(1287q^2+544q-2048)}{384}.
\end{alignat*}
The two constant words and the words of weights $q/4$ and $3q/4$ account for $2+2\cdot28=58$ words. By~\eqref{eq:total} the remaining central frequency is $X_0=16q^3-58-2(X_1+X_2+X_4)$. This proves~\eqref{eq:three}.
\end{proof}

\subsection{Comparison with the cyclic starting code}
Each code in Corollary~\ref{cor:three} is the disjoint union of $\B$ and seven other cosets of $\B$. To determine the contribution of a single nonzero coset to the weight distribution, we first account for the words in $\B$ itself.

\begin{remark}[The starting distribution]\label{rem:start}
Although Theorem~\ref{thm:distribution} assumes $t\ge1$, the formulas in Table~\ref{tab:dist} also recover the weight distribution of $\B$ at $t=0$. Setting $L=1$ gives $F=X_4=0$ and
\begin{equation*}
 X_1=\frac{q(q-1)(5q+8)}{12},\qquad X_2=\frac{q(q-1)(q-2)}{48}.
\end{equation*}
The central frequency is $X_0=2q^3-2-2(X_1+X_2)$ by~\eqref{eq:total}. These frequencies agree with Berlekamp's distribution for $\mathcal A^{(3)}$~\cite[Theorem~3, odd case]{Berlekamp1970}.
\end{remark}

The four weights $q/4$, $3q/4$ and $q/2\pm4h$ are absent from $\B$ but occur in every extremal supercode with $t\ge1$. Extremality fixes the frequencies at $q/4$ and $3q/4$. The following comparison shows why the moments then determine the frequencies at all seven weights in~\eqref{eq:seven}.

\begin{remark}[What the moment comparison determines]\label{rem:moment}
Kasami's comparison in~\cite[Lemma 3, pp.~377--379]{Kasami1971} uses power moments and a Vandermonde matrix. In our setting the two known weights $q/4,3q/4$ lie outside the seven positions of~\eqref{eq:seven}. For two extremal codes at the same $m$ and $t$, subtract their weight distributions. The difference is supported on those seven positions, since the two outside frequencies agree by Theorem~\ref{thm:bound} and the constants agree as well. Its first seven moments, of orders zero through six, vanish by~\eqref{eq:moments}. For a weight $w$ in~\eqref{eq:seven}, put $x=w-q/2$. The matrix of these equations has columns $(1,x,\ldots,x^6)^{\mathsf T}$ indexed by the seven distinct centered positions $x$, where $\mathsf T$ denotes transpose. Writing the centered positions as $x_1,\ldots,x_7$, the determinant is $\prod_{i<j}(x_j-x_i)\ne0$ over the rationals. Hence the difference vanishes. This comparison proves uniqueness once the rank and multiplicity restrictions are known. Equations~\eqref{eq:ps}--\eqref{eq:inverse} evaluate the common frequencies using the complementary pairs.
\end{remark}

\begin{samepage}
When $t=1$, an extremal supercode contains just one coset besides $\B$. Subtracting the frequencies of $\B$ from the common frequencies of these supercodes therefore gives the weight distribution of that coset.

\begin{corollary}[A single translate]\label{cor:translate}
If $f\in\RM(2,m)$ has polar rank two, the distribution of the coset $f+\B$ depends only on $m$. Its four complementary pairs are $q/4,3q/4$ and $q/2\pm jh$ for $j=1,2,4$. At each of these weights the frequency equals the difference between the corresponding entries of Table~\ref{tab:dist} evaluated at $L=2$ and $L=1$. The same subtraction gives its central frequency. There are no constant words in this coset.
\end{corollary}
\end{samepage}
\begin{proof}
Let $C'=\B+\Span{f}$. Since $\rank\pi(f)=2<m-3$, Proposition~\ref{prop:base} implies $\pi(f)\notin S$, and hence $f\notin\B$. As the alphabet is binary, we have
\[C'=\B\ \sqcup\ (f+\B),\qquad \dim C'=\dim\B+1.\]
The only nonzero coset in $\pi(C')/S$ is $\pi(f)+S$, which contains the rank-two form $\pi(f)$. Thus $C'$ is extremal by Theorem~\ref{thm:bound}. Its weight distribution follows from Theorem~\ref{thm:distribution} with $L=2$.

Write $A_w^{(L)}$ for the frequency of weight $w$ in Table~\ref{tab:dist}, taking it to be zero if $w$ is absent. By Remark~\ref{rem:start}, $A_w^{(1)}=A_w(\B)$. The disjoint union above therefore gives
\[A_w(f+\B)=A_w(C')-A_w(\B)=A_w^{(2)}-A_w^{(1)} .\]
In particular, the two constant words are in $\B$ and neither occurs in $f+\B$. Subtracting the frequencies for the four complementary pairs gives
\begin{align*}
 A_{q/4}(f+\B)&=A_{3q/4}(f+\B)=4,\\
 A_{q/2\pm4h}(f+\B)&=\frac{q^2(q-8)}{24576},\\
 A_{q/2\pm2h}(f+\B)&=\frac{q(123q^2-248q+256)}{6144},\\
 A_{q/2\pm h}(f+\B)&=\frac{q(161q^2+64q-256)}{384}.
\end{align*}
Since $q\ge512$, all four numbers are positive. The central frequency is $A_{q/2}^{(2)}-A_{q/2}^{(1)}$. It is positive as well, since $f+\A\subseteq f+\B$ and, by~\eqref{eq:coset}, $f+\A$ alone contains $2q-2^{2+1}=2q-8$ words of weight $q/2$. All the frequencies thus depend only on $m$, which proves the corollary.
\end{proof}

\subsection{An obstruction from cyclic orbits}
The cyclic shift of a binary cyclic code of length $q-1$ fixes the parity coordinate in its extension. When $m\nmid t$, the frequency at weight $q/4$ in Table~\ref{tab:dist} alone rules out this symmetry.

\begin{proposition}[Divisibility from a cycle on all but one coordinate]\label{prop:orbits}
Let $m\ge9$ be odd and $q=2^m$. If a binary code $D$ of length $q$ admits a coordinate automorphism that fixes one position and cycles the other $q-1$ positions, then
\begin{equation}\label{eq:orbit}
 (q-1)\mid A_{q/4}(D).
\end{equation}
Consequently, for any extremal $C$ in~\eqref{eq:interval} with $m\nmid t$, no such $D$ has the same weight enumerator as $C$. This includes all extremal codes with $1\le t\le m-1$.
\end{proposition}
\begin{proof}
Let $\sigma$ be the automorphism of $D$ in the hypothesis. Put $N=q-1$ and $w=q/4=2^{m-2}$. We first show that the orbit of any word of weight $w$ under $\sigma$ has size $N$. If there is no word of this weight, then $A_w(D)=0$ and~\eqref{eq:orbit} holds immediately.

Take a word $c\in D$ of weight $w$. Denote its entry at the fixed position by $\varepsilon$ and the number of ones on the remaining $N$ positions by $s$. Then $s=w-\varepsilon$. We claim that $\gcd(N,s)=1$.

If $\varepsilon=0$, then $s=w$ is a power of two and $N$ is odd. Hence $\gcd(N,s)=1$. If $\varepsilon=1$, then $s=w-1$ and $N=4w-1=4(w-1)+3$. Thus
\[ \gcd(N,s)=\gcd(4(w-1)+3,w-1)=\gcd(3,2^{m-2}-1).\]
Since $m-2$ is odd, $2^{m-2}\equiv(-1)^{m-2}\equiv-1\pmod3$. Consequently $2^{m-2}-1\not\equiv0\pmod3$, and the claim holds in this case as well.

Index the $N$ moving positions by $0,1,\ldots,N-1$ in cyclic order. Let $d$ be the least positive integer such that $\sigma^d(c)=c$. This is the size of the orbit of $c$. Write $N=ad+b$, where $0\le b<d$. Since $\sigma^N$ is the identity, we have
\[c=\sigma^N(c)=\sigma^b\bigl((\sigma^d)^a(c)\bigr)=\sigma^b(c).\]
The minimality of $d$ gives $b=0$. Hence $d\mid N$, and the entries in the moving positions satisfy $c_i=c_{i+d}$ with subscripts taken modulo $N$. The moving part therefore consists of $N/d$ copies of its first $d$ entries. Counting ones gives
\[s=\frac Nd\,\sum_{i=0}^{d-1}c_i .\]
It follows that $N/d$ divides both $s$ and $N$. Since $\gcd(N,s)=1$, we obtain $d=N$. The words of weight $w$ form a disjoint union of such orbits, which proves~\eqref{eq:orbit}.

Next, suppose that $D$ has the same weight enumerator as an extremal code $C$. By Theorem~\ref{thm:bound},
\[A_{q/4}(D)=A_{q/4}(C)=4(2^t-1).\]
As $N$ is odd,~\eqref{eq:orbit} implies $N\mid 2^t-1$. Write $t=im+j$ with $0\le j<m$. Using $2^m\equiv1\pmod N$, we have
\[2^t-1=(2^m)^i2^j-1\equiv2^j-1\pmod N,\qquad 0\le2^j-1<N.\]
Thus $N\mid4(2^t-1)$ if and only if $j=0$, or equivalently $m\mid t$. This is impossible when $m\nmid t$, in particular for $1\le t\le m-1$. This completes the proof of Proposition~\ref{prop:orbits}.
\end{proof}

The obstruction persists after one coordinate is removed. Puncturing can be handled by restoring the parity bit. For shortening we count the minimum words which were zero at the deleted coordinate.

\begin{corollary}[Puncturing and shortening at an arbitrary position]\label{cor:puncture}
Suppose $C$ is extremal with $m\nmid t$. The code obtained by puncturing $C$ at any coordinate $i$ cannot have the weight enumerator of a binary cyclic code of length $q-1$. The same conclusion holds for the shortening at $i$.
\end{corollary}
\begin{proof}
Fix an arbitrary coordinate $i$. Denote the codes obtained by puncturing and shortening $C$ at $i$ by $C_{\rm p}$ and $C_{\rm s}$, respectively. We prove the two assertions separately.

We first consider $C_{\rm p}$. Since $C\subseteq\RM(2,m)$, every word of $C$ is a sum of evaluations of multilinear monomials of degrees $j\le2$. Each such monomial has weight $2^{m-j}$, which is even. The parity check is linear, so every word $c\in C$ has even weight. In particular,
\[c_i=\sum_{j\ne i}c_j\quad\text{in }\F_2 .\]
Since $d(C)=q/4>1$, no two distinct words of $C$ can agree outside $i$. Hence puncturing is injective, and adjoining the parity bit to $C_{\rm p}$ recovers $C$ up to the position of this bit.

For a binary code $D$ of length $q-1$, let $\widetilde D$ be its parity extension. A word of even weight keeps its weight, whereas a word of odd weight gains one. Thus for every even $v$,
\[A_v(\widetilde D)=A_v(D)+A_{v-1}(D),\]
where an out-of-range frequency is zero, and all odd frequencies of $\widetilde D$ vanish. If a cyclic code $D$ had the same weight enumerator as $C_{\rm p}$, the formula would give $W_{\widetilde D}(z)=W_C(z)$. The cyclic shift of $D$ fixes the appended position of $\widetilde D$ and cycles all other positions. This contradicts Proposition~\ref{prop:orbits} since $m\nmid t$.

We next consider $C_{\rm s}$. By~\eqref{eq:minforms} the four minimum supports over each nonzero $a\in K$ form a partition of $V$. Exactly one contains $i$, and the other three correspond to words with $c_i=0$. Shortening retains these three words. Deleting their zero coordinate preserves their weights and is injective on the retained words. Moreover, no retained word of larger weight can acquire weight $q/4$. It follows that
\[ A_{q/4}(C_{\rm s})=\sum_{a\in K\setminus\{0\}}3=3(2^t-1).\]
In a cyclic code of length $q-1$, the moving positions constitute the whole coordinate set. As $\gcd(q-1,q/4)=1$, the period argument in Proposition~\ref{prop:orbits} gives orbit size $q-1$ for every word of weight $q/4$. Equality of weight enumerators would therefore imply $(q-1)\mid3(2^t-1)$. Since $m$ is odd, $2^m-1\equiv1\pmod3$, so $\gcd(q-1,3)=1$. We would have $(q-1)\mid2^t-1$, which implies $m\mid t$ by the last calculation in Proposition~\ref{prop:orbits}. This is again a contradiction. As $i$ was arbitrary, both assertions follow.
\end{proof}

At the smallest length, the obstruction can be read directly from the two lowest positive weights of a punctured code.

\begin{example}\label{ex:orbit}
For an extremal code with $m=9$ and $t=3$, the length is $512$ and the coefficient at weight $128$ is $28$. A code admitting a $511$-cycle must have that coefficient divisible by $511$. At any puncture the corresponding counts are seven at weight $127$ and twenty-one at weight $128$. Indeed the seven fibers containing the deleted point lose one position, and the other twenty-one retain their weights. The next possible weight before puncturing is $192$. Thus neither weight $127$ nor weight $128$ receives contributions from heavier words. As $\gcd(511,127)=\gcd(511,128)=1$, every cyclic orbit at either weight has size $511$. Neither of the two counts is a multiple of $511$.
\end{example}

\section{Extremal Supercodes and Their Characterization}\label{sec:extreme}
The weight distribution in Table~\ref{tab:dist} depends only on $m$ and $t$. To recover the generators of $C$ from the rank-two representatives, we need to know how these representatives behave under addition. This is where the distinction between $m\ge11$ and $m=9$ enters.

For an extremal code $C$ with $t\ge1$ let $R_a$ denote the representatives from Definition~\ref{def:extreme}. By construction $R_a+S=a$ in $K=T/S$. For $a,b\in K$, the difference between a sum of two representatives and the representative of their sum is the form
\begin{equation}\label{eq:defect}
 \Delta(a,b)=R_a+R_b+R_{a+b}\in S.
\end{equation}
Indeed, the image of this sum in $K$ is $a+b+(a+b)=0$. Since we work over $\F_2$, the condition $\Delta(a,b)=0$ is equivalent to $R_{a+b}=R_a+R_b$. If $a=0$, $b=0$, or $a=b$, we have $\Delta(a,b)=0$ because $R_0=0$. For any other pair the three summands have rank two, so subadditivity bounds the rank of $\Delta(a,b)$ by six. This observation gives both the converse for $m\ge11$ and the precise obstruction to it for $m=9$.

\subsection{A converse for odd \texorpdfstring{$m\ge11$}{m at least 11}}

For $m\ge11$, the lower bound on the rank of a nonzero member of $S$ exceeds six. This will allow us to apply Theorem~\ref{thm:class} to a linear space of representatives and then lift its basis to quadratic generators.
\begin{theorem}[Equality in the multiplicity bound]\label{thm:converse}
Suppose $m\ge11$ is odd and $t\ge1$. A code in~\eqref{eq:interval} is extremal if and only if it can be written as $C_{\mathrm{I}}(t)$ for some independent $\ell_0,\ldots,\ell_t\in V^*$, or as $\CaseB$ for some independent $\ell_1,\ell_2,\ell_3\in V^*$ when $t=3$. In particular, equality is possible exactly for $1\le t\le m-1$. For $t\ge4$ only the common-factor construction occurs.
\end{theorem}
\begin{proof}
We first prove the necessity. Suppose that $A_{q/4}(C)=4(2^t-1)$. According to Theorem~\ref{thm:bound}, for every nonzero $a\in K$ there exists a unique rank-two representative $R_a$. Put $R_0=0$. In order to apply Theorem~\ref{thm:class}, we show that these representatives form a linear space.

Let $a,b\in K$ be arbitrary. If $a=0$, $b=0$ or $a=b$, then $R_a+R_b=R_{a+b}$. Otherwise $a,b,a+b$ are all nonzero. By~\eqref{eq:defect}, $\Delta(a,b)=R_a+R_b+R_{a+b}\in S$. If $\Delta(a,b)\ne0$, Proposition~\ref{prop:base} gives
\[8\le m-3\le\rank\Delta(a,b) \le\rank R_a+\rank R_b+\rank R_{a+b}=2+2+2=6,\]
a contradiction. Hence $R_a+R_b=R_{a+b}$ for all $a,b\in K$.

Consider the two linear maps
\[\sigma\colon K\longrightarrow T,\quad a\longmapsto R_a,\qquad\quad p\colon T\longrightarrow K,\quad R\longmapsto R+S.\]
By the definition of $R_a$, we have $p(\sigma(a))=a$. Thus $\sigma$ is injective, and $U=\im\sigma$ has dimension $t$. If $R_a\in U\cap S$, then $a=p(R_a)=0$ and $R_a=0$. Moreover, given $R\in T$, put $a=p(R)$. Then $R+R_a\in S$ and $R=(R+R_a)+R_a$. This proves that $T=S\oplus U$.

Every nonzero element of $U$ has rank two. By Theorem~\ref{thm:class}, a basis $F_1,\ldots,F_t$ of $U$ can be chosen in one of the following two ways.

\emph{Case 1.} There are independent $\ell_0,\ldots,\ell_t\in V^*$ such that $F_i=[\ell_0,\ell_i]$ for $1\le i\le t$. In this case put $g_i=\ell_0\ell_i$.

\emph{Case 2.} We have $t=3$ and there are independent $\ell_1,\ell_2,\ell_3\in V^*$ such that $F_1=[\ell_1,\ell_2]$, $F_2=[\ell_1,\ell_3]$ and $F_3=[\ell_2,\ell_3]$. In this case put $g_1=\ell_1\ell_2$, $g_2=\ell_1\ell_3$ and $g_3=\ell_2\ell_3$.

In either case $\pi(g_i)=F_i$ by~\eqref{eq:bracket}. We next show that $C=\B+\Span{g_1,\ldots,g_t}$. Since $F_i\in T=\pi(C)$, there exists $f_i\in C$ satisfying $\pi(f_i)=F_i$. Consequently,
\[\pi(g_i+f_i)=F_i+F_i=0,\qquad g_i+f_i\in\ker\pi=\A\subseteq C.\]
Thus $g_i\in C$ for every $i$, which gives $\B+\Span{g_1,\ldots,g_t}\subseteq C$.

For the opposite inclusion, take any $f\in C$. From $T=S\oplus U$ we can write $\pi(f)=B+\sum_{i=1}^t\alpha_iF_i$ with $B\in S$ and $\alpha_i\in\F_2$. Choose $b\in\B$ such that $\pi(b)=B$. Then
\[\pi\Bigl(f+b+\sum_{i=1}^t\alpha_i\,g_i\Bigr)=\pi(f)+B+\sum_{i=1}^t\alpha_i\,F_i=0 .\]
By Lemma~\ref{lem:polar}, $f+b+\sum_i\alpha_i g_i\in\A\subseteq\B$, so $f\in\B+\Span{g_1,\ldots,g_t}$. This proves the required equality in the original coordinates. In Case~1 we obtain~\eqref{eq:typeI}, and in Case~2 we obtain~\eqref{eq:typeII}.

Conversely, for each of the two stated constructions, Proposition~\ref{prop:construct} gives $A_{q/4}(C)=4(2^t-1)$. This proves the sufficiency. In Case~1 the $t+1$ independent functions belong to the $m$-dimensional space $V^*$, so $t\le m-1$. For every $1\le t\le m-1$ such a choice is possible. Case~2 only occurs at $t=3$, which also lies in this range. Hence equality is possible exactly for the stated values of $t$, and only Case~1 can occur when $t\ge4$. This completes the proof of Theorem~\ref{thm:converse}.
\end{proof}

The lifting step took place on the original coordinate set $V$. This matters when interpreting the scope of the classification.

\begin{remark}\label{rem:types}
Theorem~\ref{thm:converse} classifies the form of the added generators with $\B$ fixed. A change of binary coordinates taking one list of independent linear functions to another may change $\B$. Consequently the theorem does not count the permutation equivalence classes within either type. Section~\ref{sec:ghw} separates the two types by invariants intrinsic to the codes.
\end{remark}

\subsection{Additivity on a two-dimensional subspace}
At $m=9$, the estimate in~\eqref{eq:defect} allows a nonzero sum of rank six. We can detect precisely where this happens by studying the three indices in each two-dimensional subspace of $K$.

We return to arbitrary odd $m\ge9$. Recall that $E_a=\im\rho_{R_a}\le V^*$ for $a\ne0$. Different indices give different planes by Lemma~\ref{lem:polar}. As in Definition~\ref{def:projective}, a projective line in $K$ has the form $\{a,b,a+b\}$ for distinct nonzero $a,b$. We say that the representatives are additive on the line if $\Delta(a,b)=0$. The condition is symmetric in its three points.

The next lemma translates this condition into a test on the corresponding image planes. In particular, a direct sum in its second alternative is a statement about all three planes together.

\begin{lemma}[The two configurations on a projective line]\label{lem:line}
Let $C$ be extremal and $t\ge2$. For each projective line $\{a,b,a+b\}$ in $K$ precisely one of the following holds.
\begin{enumerate}
\item The three representatives sum to zero. Each pair of their image planes intersects in a one-dimensional subspace.
\item The three representatives sum to a form of rank six in $S$. Their image planes have a direct sum of dimension six. This case requires $m=9$.
\end{enumerate}
\end{lemma}
\begin{proof}
Let $a,b$ be distinct nonzero elements of $K$ and put $c=a+b$. Since $R_a+S=a$, $R_b+S=b$ and $R_c+S=c$, we have
\[\Delta(a,b)=R_a+R_b+R_c\in S.\]
We distinguish two cases according to whether this sum is zero.

\emph{Case 1. $\Delta(a,b)=0$.} Then
\[R_a+R_b=R_c,\qquad R_a+R_c=R_b,\qquad R_b+R_c=R_a.\]
Each right-hand side has rank two. Applying Lemma~\ref{lem:meet} to the three pairs, we obtain
\[\dim(E_a\cap E_b)=\dim(E_a\cap E_c)=\dim(E_b\cap E_c)=1.\]
Conversely, suppose that one of the intersections, say $E_a\cap E_b$, is nonzero. Since the two planes are distinct, it has dimension one. Thus $R_a+R_b$ has rank two by Lemma~\ref{lem:meet}. It represents $a+b=c$, so the uniqueness in Theorem~\ref{thm:bound} implies $R_a+R_b=R_c$. Hence the sum is zero whenever any two of the three planes intersect nontrivially.

\emph{Case 2. $\Delta(a,b)\ne0$.} From Proposition~\ref{prop:base}, we have
\[6\le m-3\le\rank\Delta(a,b)\le\rank R_a+\rank R_b+\rank R_c=6.\]
Consequently $m=9$ and $\rank\Delta(a,b)=6$. For any $x\in V$,
\[\rho_{\Delta(a,b)}(x)=\rho_{R_a}(x)+\rho_{R_b}(x)+\rho_{R_c}(x)\in E_a+E_b+E_c.\]
It follows that
\[6=\dim\im\rho_{\Delta(a,b)}\le\dim(E_a+E_b+E_c)\le\dim E_a+\dim E_b+\dim E_c=6.\]
In particular the addition map $(u,v,w)\mapsto u+v+w$ from the external direct sum of the three planes onto $E_a+E_b+E_c$ has a six-dimensional domain and a six-dimensional image. Its kernel is therefore zero. Thus the sum of all three planes is direct, as claimed. The two cases exhaust the possibilities and prove Lemma~\ref{lem:line}.
\end{proof}

\subsection{Seven nonzero cosets}
Suppose $t=3$. The seven nonzero vectors of $K$ are the points of the Fano plane. Each pair of points determines one line and each line contains three pairs. Thus there are $\binom72/3=7$ lines. Each point lies on three of them, since the other six points occur in pairs on the lines through it. Let $\lambda(C)$ count the lines on which the representatives are additive.

A priori the test of Lemma~\ref{lem:line} could succeed on any number of the seven lines. The incidence relations in the Fano plane rule out four of those counts.

\begin{theorem}[Possible line counts]\label{thm:lines}
For an extremal supercode with $t=3$ and odd $m\ge9$,
\[\lambda(C)\in\{0,1,2,7\}.\]
We have $\lambda(C)=7$ if and only if $C$ is of type (I) with $t=3$ or of type (II), as defined in~\eqref{eq:typeI} and~\eqref{eq:typeII}. Each of $0,1,2$ occurs at $m=9$ and is impossible for $m\ge11$.
\end{theorem}
\begin{proof}
We first show that $\lambda(C)\ge3$ implies $\lambda(C)=7$. Suppose that the representatives are additive on three distinct lines $\mathcal L_1,\mathcal L_2,\mathcal L_3$. For any two of these lines the corresponding two-dimensional subspaces of $K$ are distinct and span $K$. Their intersection has dimension $2+2-3=1$, so the two lines meet in exactly one point. If two of the three intersection points coincide, this point belongs to all three lines. According to the positions of the intersection points, we consider the following two cases.

\emph{Case 1. The three intersection points are distinct.}
Let $a,b,c$ be the unique points of $\mathcal L_1\cap \mathcal L_2$, $\mathcal L_1\cap \mathcal L_3$ and $\mathcal L_2\cap \mathcal L_3$, respectively. If $a,b,c$ were collinear, the line through $a,b$ would also be the line through $a,c$, which would give $\mathcal L_1=\mathcal L_2$. Hence the three points are not collinear. Over $\F_2$ a dependence among three distinct nonzero vectors would give $a+b+c=0$. Thus $a,b,c$ are independent and form a basis of $K$.

By the choice of $\mathcal L_1,\mathcal L_2,\mathcal L_3$, we have
\[R_{a+b}=R_a+R_b,\qquad R_{a+c}=R_a+R_c,\qquad R_{b+c}=R_b+R_c.\]
It remains to determine $R_{a+b+c}$. By Lemma~\ref{lem:line}, each pair of $E_a,E_b,E_c$ intersects in a one-dimensional subspace. We claim that $\rank(R_a+R_b+R_c)\le2$.

If $E_a\cap E_b\cap E_c\ne\{0\}$, choose a nonzero $u$ in this intersection. For each $i\in\{a,b,c\}$ choose $v_i$ such that $E_i=\Span{u,v_i}$. By Lemma~\ref{lem:polar},
\[R_a+R_b+R_c=[u,v_a]+[u,v_b]+[u,v_c]=[u,v_a+v_b+v_c],\]
which has rank at most two. If $E_a\cap E_b\cap E_c=\{0\}$, the lines $E_c\cap E_a$ and $E_c\cap E_b$ are distinct. As both belong to the plane $E_c$, we have
\[E_c=(E_c\cap E_a)+(E_c\cap E_b)\subseteq E_a+E_b,\qquad \dim(E_a+E_b)=2+2-1=3 .\]
Consequently the image of $\rho_{R_a+R_b+R_c}$ is contained in $E_a+E_b$. Its dimension is at most three and is even, so again the rank is at most two.

On the other hand, $(R_a+R_b+R_c)+S=a+b+c\ne0$. Thus the form $R_a+R_b+R_c$ is nonzero and has rank exactly two. By the uniqueness in Theorem~\ref{thm:bound}, we obtain
\[R_{a+b+c}=R_a+R_b+R_c.\]
The four identities for $a+b,a+c,b+c,a+b+c$ determine the representatives at all points outside the chosen basis. Together with $R_0=0$, they give
\[R_{\alpha a+\beta b+\gamma c}=\alpha R_a+\beta R_b+\gamma R_c\qquad(\alpha,\beta,\gamma\in\F_2).\]
Hence the representatives are additive on all seven lines.

\emph{Case 2. The three lines have a common point $a$.}
Write $E_a=\Span{u,v}$. Each of the three lines through $a$ contains two further points, and no two of the lines share another point. Thus for each $b\in K\setminus\{0,a\}$, the line through $a,b$ is one of the three chosen lines. By Lemma~\ref{lem:line}, $\dim(E_a\cap E_b)=1$. Let $z$ be the nonzero element of this intersection and choose $w$ such that $E_b=\Span{z,w}$. Then $z\in\{u,v,u+v\}$, and
\[R_b=[z,w]=
 \begin{cases}
 [u,w],&z=u,\\
 [v,w],&z=v,\\
 [u,w]+[v,w],&z=u+v.
 \end{cases}\]
For convenience, put $W=\{[u,x]+[v,y]:x,y\in V^*\}$. By bilinearity of the bracket, $W$ is a linear space. The preceding expressions show that $R_b\in W$ for each $b\ne0,a$. Also $R_a=[u,v]\in W$ and $R_0=0\in W$. For arbitrary $x,y\in V^*$,
\[\im\rho_{[u,x]+[v,y]}\subseteq\Span{u,v,x,y}.\]
Therefore every form in $W$ has rank at most four. By Proposition~\ref{prop:base}, every nonzero form in $S$ has rank at least six, so $W\cap S=\{0\}$. It follows from~\eqref{eq:defect} that for all $b,c\in K$,
\[R_b+R_c+R_{b+c}\in W\cap S=\{0\}.\]
This proves additivity on all seven lines in Case~2 as well.

From the two cases, $\lambda(C)$ can only be $0,1,2$ or $7$. We next characterize the last value. If $\lambda(C)=7$, the preceding additivity relations, together with those for $a=0$, $b=0$ and $a=b$, show that $a\mapsto R_a$ is linear. Its image $U$ has dimension three and $T=S\oplus U$, since the quotient map sends $R_a$ to $a$. Theorem~\ref{thm:class} gives type (I) or (II) for $U$. The passage from a basis of $U$ to products in $C$ in the proof of Theorem~\ref{thm:converse} uses only $\ker\pi=\A\subseteq\B$. It therefore applies also at $m=9$ once linearity has been established. Conversely, in both constructions the polar forms of the three products span a linear space meeting $S$ only in zero. Its seven nonzero elements have rank two by Proposition~\ref{prop:construct}. Uniqueness identifies them with the $R_a$, giving $\lambda(C)=7$.

If $\lambda(C)<7$, at least one line fails additivity, so Lemma~\ref{lem:line} forces $m=9$. All three remaining values occur at length $512$. The codes in rows~3, 5 and~10 of Table~\ref{tab:examples} are extremal with $t=3$ and have $\lambda(C)=2,1,0$, respectively. Appendix~\ref{app:cert} verifies the certificates, and Appendix~\ref{app:invariants} establishes extremality and computes the line counts.
\end{proof}

\subsection{Disjoint pairs of minimum-weight supports}
The definition of $\lambda(C)$ uses the chosen subcode $\B$ and the quotient $K$. To compare codes under a permutation that may move $\B$, we express the same information in terms of supports.

Define $J(C)$ to be the number of unordered pairs of distinct minimum-weight words with disjoint supports. In a binary code the support determines the word. The number $J(C)$ is therefore invariant under arbitrary coordinate permutations, regardless of the choice of $\B$ inside $C$.

\begin{proposition}[Recovering the line count from supports]\label{prop:J}
If $C$ is extremal and $t=3$, then
\begin{equation}\label{eq:J}
 J(C)=42+24\lambda(C)\in\{42,66,90,210\}.
\end{equation}
In particular the line count, defined using the quotient by $S$, can be recovered from the code alone.
\end{proposition}
\begin{proof}
Let $a\in K\setminus\{0\}$ and write $E_a=\Span{u,v}$. According to~\eqref{eq:minforms}, the support of the minimum word $(u+\alpha)(v+\beta)$ is
\[\{\,x\in V:u(x)=1+\alpha,\enspace v(x)=1+\beta\,\},\qquad\alpha,\beta\in\F_2.\]
These four sets partition $V$. A change of basis of $E_a$ induces an invertible linear transformation of $\F_2^2$, which merely permutes the four labels of the fibers. Hence we may choose any convenient basis of $E_a$ in the following count.

Let $c,d$ be distinct minimum words. We count the unordered pairs $\{c,d\}$ with disjoint supports according to their indices $a=\tau(c)$ and $b=\tau(d)$.

\emph{Case 1. $a=b$.} The two supports are different fibers of the same partition and are therefore disjoint. There are four minimum words over each of the seven indices. Thus the contribution to $J(C)$ in this case is $7\binom42=42$.

\emph{Case 2. $a\ne b$ and $E_a\cap E_b=\{0\}$.} Choose bases $u,v$ of $E_a$ and $w,z$ of $E_b$. Since $u,v,w,z$ are independent, the map $x\mapsto(u(x),v(x),w(x),z(x))$ is onto $\F_2^4$. Its kernel has dimension $m-4$. Each choice of a fiber in each partition prescribes the four values, so their intersection is a translate of this kernel and has size $2^{m-4}=q/16$. Thus none of the $4\cdot4$ pairs has disjoint supports.

\emph{Case 3. $a\ne b$ and $\dim(E_a\cap E_b)=1$.} Let $u$ generate the intersection and choose $v,w$ such that $E_a=\Span{u,v}$ and $E_b=\Span{u,w}$. Then $u,v,w$ are independent. Fix a support in the first partition by prescribing $u(x)=\alpha$ and $v(x)=\beta$. A support in the second partition prescribes $u(x)=\gamma$ and $w(x)=\delta$. If $\gamma\ne\alpha$, the two conditions on $u(x)$ are incompatible and the supports are disjoint for both choices of $\delta$. If $\gamma=\alpha$, the three independent equations have $2^{m-3}=q/8$ common solutions for each $\delta$. Consequently, each of the four supports in the first partition is disjoint from exactly two supports in the second partition and meets each of the other two in $q/8$ points. Hence, among the $4\times 4=16$ pairs of supports, exactly eight are disjoint and the remaining eight intersect in $q/8$ points. For a fixed unordered pair of indices we choose one of the two partitions first, so each pair of words is counted once.

By Lemma~\ref{lem:line}, Case~3 occurs precisely for pairs of indices on an additive line. Each such line contains $\binom32=3$ pairs, and any two distinct indices determine a unique line. Summing the contributions of the three cases, we obtain
\[J(C)=7\,\binom42+8\,\binom32\,\lambda(C)=42+24\lambda(C).\]
Now Theorem~\ref{thm:lines} gives $J(C)\in\{42,66,90,210\}$. Since disjointness of supports is preserved by every coordinate permutation, $\lambda(C)=(J(C)-42)/24$ is determined by the code alone. This proves Proposition~\ref{prop:J}.
\end{proof}

For $t=3$, both constructions have $\lambda(C)=7$ and therefore $J(C)=210$. To separate them we turn from pairs of supports to supports of whole subcodes.

\section{Generalized Hamming Weights and Inequivalence}\label{sec:ghw}
The invariant $J(C)$ counts disjoint pairs, but for the two constructions with $t=3$ even this count agrees. We now ask how small the union of the supports of $r$ independent words can be. For an extremal code $C$ with $t\ge1$, put
\[H=H(C)=\Span{c\in C:\wt(c)=q/4}.\]
As in Definition~\ref{def:ghw}, $d_r(C)$ denotes the minimum support size of an $r$-dimensional subcode of $C$ and $N_r(C)$ counts the subcodes attaining it. We first describe $H$ in terms of the planes $E_a$. We then show why subcodes with very small support must lie in $H$. This second step is needed because a computation within $H$ alone gives only an upper bound on the generalized weights of $C$.

\subsection{The span of the minimum words}
Let $U_C=\Span{R_a:a\in K\setminus\{0\}}$ and $P_C=\sum_{a\ne0}E_a\le V^*$, where the sum denotes the span of the union of the planes. Define $s_C=\dim U_C$ and $p_C=\dim P_C$. The first dimension is taken in $T$ before reduction modulo $S$, and the second in $V^*$. The quotient map sends $U_C$ onto $K$, so
\[s_C=t+\dim(U_C\cap S).\]
A nonzero $\Delta(a,b)$ belongs to $U_C\cap S$ and therefore forces $s_C>t$. The following formula keeps track of both the quadratic and the affine contributions to $H$.

\begin{lemma}[The minimum-word span and its dimension]\label{lem:H}
Let $C$ be extremal with $t\ge1$. For each $a\in K\setminus\{0\}$ choose a basis $u_a,v_a$ of $E_a$. Then
\begin{equation}\label{eq:H}
 H=\Span{\one}+P_C+\Span{\,u_a v_a:a\ne0\,},\qquad
 \dim H=1+p_C+s_C .
\end{equation}
Here we identify $P_C$ with its evaluation code in $\A$.
\end{lemma}
\begin{proof}
We first prove the assertion concerning the generators of $H$. Fix $a\in K\setminus\{0\}$ and let $u_a,v_a$ be a basis of $E_a$. By Lemma~\ref{lem:polar}, $\pi(u_av_a)=[u_a,v_a]=R_a$. Since $R_a\in\pi(C)$, we may take $f_a\in C$ with $\pi(f_a)=R_a$. Then $u_av_a+f_a\in\ker\pi=\A\subseteq C$, so $u_av_a\in C_{R_a}$.

For convenience, write $c_{\alpha\beta}=(u_a+\alpha)(v_a+\beta)$ for $\alpha,\beta\in\F_2$. By~\eqref{eq:minforms} these are exactly the four minimum words over $a$. Expanding the products gives
\begin{alignat*}{2}
 c_{00}&=u_av_a,&\qquad\quad c_{01}&=u_av_a+u_a,\\
 c_{10}&=u_av_a+v_a,&\qquad\quad c_{11}&=u_av_a+u_a+v_a+\one .
\end{alignat*}
It follows that all four words belong to $\Span{\one,u_a,v_a,u_av_a}$. Conversely,
\[u_av_a=c_{00},\qquad u_a=c_{00}+c_{01},\qquad v_a=c_{00}+c_{10},\qquad \one=c_{00}+c_{01}+c_{10}+c_{11}.\]
Hence the four words span precisely $\Span{\one,u_a,v_a,u_av_a}$. By Theorem~\ref{thm:bound} every minimum word of $C$ occurs over exactly one nonzero $a$. Taking the span over all these indices and using $P_C=\sum_{a\ne0}E_a$, we have
\[H=\Span{\one}+P_C+\Span{\,u_av_a:a\ne0\,}.\]

Next, consider the restriction of $\pi$ to $H$. Since the constant and the linear functions have zero polar form, we obtain
\[ \pi(H)=\Span{\,\pi(u_av_a):a\ne0\,}=\Span{\,R_a:a\ne0\,}=U_C .\]
We show that $\ker(\pi|_H)=\Span{\one}+P_C$. The inclusion $\Span{\one}+P_C\subseteq\ker(\pi|_H)$ follows from the first assertion. For the reverse inclusion put
\[P_C^\circ=\{\,z\in V:u(z)=0\text{ for all }u\in P_C\,\}.\]
For every $z\in P_C^\circ$ and $x\in V$ we have $u(x+z)=u(x)$ for $u\in P_C$. In particular both factors of each product $u_av_a$ have this property. Thus every generator of $H$, and hence every $f\in H$, satisfies $f(x+z)=f(x)$.

Let $f\in\ker(\pi|_H)$. By Lemma~\ref{lem:polar}, $f=e\one+w$ for some $e\in\F_2$ and $w\in V^*$. Taking $x=0$ in the preceding identity, we get $w(z)=f(z)+f(0)=0$ for every $z\in P_C^\circ$. To see that $w\in P_C$, extend a basis $w_1,\ldots,w_{p_C}$ of $P_C$ to a basis $w_1,\ldots,w_m$ of $V^*$ and let $z_1,\ldots,z_m$ be the dual basis in $V$. Write $w=\sum_{i=1}^m\alpha_i w_i$. For $j>p_C$ we have $w_i(z_j)=0$ for $1\le i\le p_C$, so $z_j\in P_C^\circ$. Consequently,
\[\alpha_j=\sum_{i=1}^m\alpha_i\,w_i(z_j)=w(z_j)=0\qquad(j>p_C).\]
This gives $w\in P_C$ and proves the reverse inclusion. In particular, a linear combination of the products with zero polar form introduces no further linear functions.

Since each member of $P_C$ vanishes at zero and $\one$ does not, the kernel has dimension $1+p_C$. By the dimension formula for the linear map $\pi|_H$,
\[\dim H=\dim\ker(\pi\rvert_H)+\dim\pi(H)=1+p_C+s_C.\]
This completes the proof of Lemma~\ref{lem:H}.
\end{proof}

For the two constructions, the description of $H$ gives more than its dimension. Grouping coordinates that have the same values under the generating linear functions reduces each support calculation to a shorter code.

Let $\mathcal E_8$ be the binary even-weight code of length eight. Write $H_{\mathrm{I}}(t)=H(C_{\mathrm{I}}(t))$ and $\HB=H(\CaseB)$. We use $\cong$ for permutation equivalence of codes and $\simeq$ for vector space isomorphism. As in Definition~\ref{def:rep}, $\operatorname{Rep}_b$ repeats each coordinate $b$ times.
\begin{proposition}[Coordinate descriptions for types (I) and (II)]\label{prop:spans}
For type (I) with $1\le t\le m-1$ and type (II) with $t=3$, respectively, the minimum-word spans satisfy
\begin{align}
 H_{\mathrm{I}}(t)&\cong\operatorname{Rep}_{q/2^{t+1}}\bigl(\RM(1,t)\oplus\RM(1,t)\bigr),\label{eq:split}\\
 \HB&\cong\operatorname{Rep}_{q/8}(\mathcal E_8).\label{eq:even}
\end{align}
In particular $\dim H_{\mathrm{I}}(t)=2t+2$ and $\dim\HB=7$.
\end{proposition}
\begin{proof}
We determine the words of the two minimum-word spans by applying Lemma~\ref{lem:H} to their respective image planes.

\emph{Case 1. The common-factor construction.}
By the proof of Proposition~\ref{prop:construct}, the nonzero representatives are $[\ell_0,u]$, where $u$ runs through the $2^t-1$ nonzero linear combinations of $\ell_1,\ldots,\ell_t$. The corresponding planes are $\Span{\ell_0,u}$. They span $\Span{\ell_0,\ldots,\ell_t}$, and the products $\ell_0 u$ span $\Span{\ell_0\ell_i:1\le i\le t}$. Thus~\eqref{eq:H} gives
\[H_{\mathrm{I}}(t)=\Span{\one,\,\ell_0,\,\ell_1,\ldots,\ell_t,\quad\ell_0\ell_1,\ldots,\ell_0\ell_t}.\]
Consider the map
\[V\longrightarrow\F_2^{t+1},\qquad x\longmapsto(\ell_0(x),\ell_1(x),\ldots,\ell_t(x)).\]
The linear independence of the $\ell_i$ implies that this map is onto. Its kernel has dimension $m-t-1$, so each assignment has $2^{m-t-1}=q/2^{t+1}$ preimages. All the displayed generators are constant on each fiber. After grouping the coordinates in the same fiber and retaining one position from each group, put $x_0=\ell_0(x)$ and $y=(\ell_1(x),\ldots,\ell_t(x))$. An arbitrary word on the resulting $2^{t+1}$ positions is given by
\[f(x_0,y)=b+\alpha x_0+u(y)+x_0v(y),\]
where $b,\alpha\in\F_2$ and $u,v$ are linear functions of $y$. Its restrictions to the two halves are
\[f(0,y)=b+u(y),\qquad f(1,y)=b+\alpha+u(y)+v(y).\]
Both belong to $\RM(1,t)$. Conversely, given any two affine functions $b_0+u_0(y)$ and $b_1+u_1(y)$, take
\[b=b_0,\qquad \alpha=b_0+b_1,\qquad u=u_0,\qquad v=u_0+u_1.\]
Substitution gives exactly the two prescribed restrictions. Hence the two halves can be chosen independently. Restoring the $q/2^{t+1}$ copies of each position gives~\eqref{eq:split}, and $\dim H_{\mathrm{I}}(t)=2\dim\RM(1,t)=2t+2$.

\emph{Case 2. The pairwise-product construction.}
Put $P=\Span{\ell_1,\ell_2,\ell_3}$. By the polar matrix in the proof of Proposition~\ref{prop:construct}, every image plane is contained in $P$. The three generators give the planes $\Span{\ell_1,\ell_2}$, $\Span{\ell_1,\ell_3}$ and $\Span{\ell_2,\ell_3}$. Thus $P_C=P$, and by Lemma~\ref{lem:H} the three products $\ell_1\ell_2,\ell_1\ell_3,\ell_2\ell_3$ belong to $\HB$. For any other pair $u_a=\sum_i\alpha_i\ell_i$, $v_a=\sum_i\beta_i\ell_i$ in $P$, we have
\[u_av_a=\sum_{i=1}^3\alpha_i\beta_i\ell_i+\sum_{\mkern-12mu 1\le i<j\le3\mkern-12mu}(\alpha_i\beta_j+\alpha_j\beta_i)\,\ell_i\ell_j,\]
since $\ell_i^2=\ell_i$ as Boolean functions. It follows that
\[\HB=\Span{\one,\,\ell_1,\,\ell_2,\,\ell_3,\quad\ell_1\ell_2,\,\ell_1\ell_3,\,\ell_2\ell_3}.\]
Each of the eight assignments to $(\ell_1,\ell_2,\ell_3)$ occurs $q/8$ times by independence. On retaining one position for each assignment, the displayed span consists of all functions of degree at most two on three variables.

The constant, linear and quadratic monomials on these eight positions have weights $8,4,2$, respectively. Hence each satisfies the even-parity check, and so does their span. By uniqueness of the multilinear representation, this span has dimension $1+3+3=7$. The single parity equation on eight coordinates also leaves dimension $8-1=7$. Therefore the span is exactly $\mathcal E_8$. Repeating each position $q/8$ times gives~\eqref{eq:even}. As repetition is injective, $\dim\HB=7$. This completes the proof of Proposition~\ref{prop:spans}.
\end{proof}

\subsection{A lower bound outside the minimum-word span}

The previous proposition describes subcodes contained in $H$. To use it for $d_r(C)$ and $N_r(C)$, we need a bound for any competing subcode with at least one word outside $H$. Lemma~\ref{lem:ranks} supplies a gap above the minimum weight, and linearity forces many words of such a subcode into that higher range.
\begin{lemma}[Subcodes not contained in $H(C)$]\label{lem:outside}
Let $C$ be extremal with $t\ge1$. Let $D\le C$ have dimension $r\ge1$ and suppose $D\not\subseteq H(C)$. Then
\begin{equation}\label{eq:outside}
 |\supp(D)|\ge\frac{3q}{8}+\left(1-2^{1-r}\right)\,\frac q4.
\end{equation}
In particular, the right-hand side equals $q/2$ for $r=2$, $9q/16$ for $r=3$, and is strictly greater than $q/2$ for every $r\ge3$.
\end{lemma}
\begin{proof}
Put $s=\dim(D\cap H)$, where $H=H(C)$. Since $D\not\subseteq H$ and $\dim D=r$, we have $s\le r-1$. Hence
\[|D\setminus H|=|D|-|D\cap H|=2^r-2^s\ge2^r-2^{r-1}=2^{r-1}.\]
Let $c\in D\setminus H$. Then $c\ne0$, and $\wt(c)\ne q/4$ since all the minimum words of $C$ belong to $H$. According to Lemma~\ref{lem:ranks} and~\eqref{eq:gap},
\[\wt(c)\ge q/2-4h\ge3q/8.\]
Choose a subset $Y$ of $D\setminus H$ of size $2^{r-1}$. There are $2^r-1-2^{r-1}=2^{r-1}-1$ remaining nonzero words of $D$, each of weight at least $d(C)=q/4$. Applying Lemma~\ref{lem:support} to $D$, we obtain
\begin{align*}
 2^{r-1}\,|\supp(D)|
 =\sum_{c\in Y}\wt(c)+\sum_{\mkern-24mu c\in D\setminus(Y\cup\{0\})\mkern-24mu}\wt(c)
 \ge 2^{r-1}\,\frac{3q}{8}+(2^{r-1}-1)\,\frac q4 .
\end{align*}
Dividing both sides by $2^{r-1}$ gives
\[|\supp(D)|\ge\frac{3q}{8}+\left(1-2^{1-r}\right)\,\frac q4=\frac{5q}{8}-\frac{q}{2^{r+1}}.\]
For $r=2$ and $r=3$ the last expression is $5q/8-q/8=q/2$ and $5q/8-q/16=9q/16$, respectively. Since it increases with $r$, it is strictly greater than $q/2$ for all $r\ge3$. This proves Lemma~\ref{lem:outside}.
\end{proof}

\subsection{Small generalized weights of the two constructions}
If a subcode of $H$ has support strictly smaller than the bound in~\eqref{eq:outside}, every minimizer of that dimension in $C$ lies in $H$. Thus in this range the calculation inside $H$ gives both the minimum and the exact number of attaining subcodes.

The common-factor construction has a particularly simple initial weight hierarchy. We use the Gaussian coefficient of Lemma~\ref{lem:binomial} to keep track of all subspaces of the linear parts.

\begin{theorem}[Common-factor construction]\label{thm:commonGHW}
For $1\le t\le m-1$ and $1\le r\le t$,
\begin{equation*}
 d_r(C_{\mathrm{I}}(t))=\frac q2\,(1-2^{-r}),\qquad N_r(C_{\mathrm{I}}(t))=2^{r+1}\,\binomtwo{t}{r}.
\end{equation*}
For $2\le t\le m-1$ one also has $d_{t+1}(C_{\mathrm{I}}(t))=q/2$ and $N_{t+1}(C_{\mathrm{I}}(t))=2$.
\end{theorem}
\begin{proof}
We first determine the minimum support size and the number of subcodes attaining it in $H=H_{\mathrm{I}}(t)$. We then compare this size with the lower bound in Lemma~\ref{lem:outside}. By Proposition~\ref{prop:spans}, before coordinate repetition the code in~\eqref{eq:split} is
\[H'=\RM(1,t)\oplus\RM(1,t).\]
The repetition map is a linear isomorphism from $H'$ onto the repeated code. It induces a bijection on the subcodes of each dimension and multiplies each support size by $q/2^{t+1}$.

Let $D$ be an $r$-dimensional subcode of $H'$ and denote its projections onto the first and second blocks of $2^t$ positions by $D_0$ and $D_1$, respectively. A position in block $i$ belongs to $\supp(D)$ if and only if some word of $D_i$ is nonzero there. Since the two blocks are disjoint, we have
\[|\supp(D)|=|\supp(D_0)|+|\supp(D_1)|.\]
This equality holds even if the two projections of the words of $D$ satisfy linear relations. We consider two cases according to the projections.

\emph{Case 1. Exactly one of $D_0,D_1$ is nonzero.}
By symmetry, assume that $D_1=\{0\}$. Then $D$ is identified with the $r$-dimensional space $D_0$ of affine functions on $\F_2^t$. If the constant function $\one$ on this block belongs to $D_0$, clearly $|\supp(D)|=2^t$.

Suppose now that $\one\notin D_0$. Consider the linear map
\[\varphi\colon D_0\longrightarrow(\F_2^t)^*,\qquad \ell+b\longmapsto\ell,\qquad b\in\F_2 .\]
An element of $\ker\varphi$ is constant. Since $\one\notin D_0$, we have $\ker\varphi=\{0\}$. Thus $W=\varphi(D_0)$ has dimension $r$, which implies $r\le t$. For any $\ell\in W$, let $\ell+\eta(\ell)$ be the unique word of $D_0$ with linear part $\ell$. For $\ell,\ell'\in W$, closure of $D_0$ under addition and uniqueness of this word give
\[(\ell+\eta(\ell))+(\ell'+\eta(\ell'))=(\ell+\ell')+\eta(\ell+\ell'),\qquad\eta(\ell+\ell')=\eta(\ell)+\eta(\ell').\]
It follows that $\eta$ is a linear functional on $W$. Conversely, for any $r$-dimensional $W\le(\F_2^t)^*$ and any $\eta\in W^*$ the set
\[D_0(W,\eta)=\{\,\ell+\eta(\ell):\ell\in W\,\}\]
is an $r$-dimensional subcode of $\RM(1,t)$ which does not contain $\one$.

To calculate its support, choose a basis $\ell'_1,\ldots,\ell'_r$ of $W$. For $y\in\F_2^t$, by linearity of $\eta$ we have
\begin{align*}
 y\notin\supp(D_0(W,\eta))
 &\;\Longleftrightarrow\; \ell(y)=\eta(\ell)\quad\text{for every }\ell\in W\\
 &\;\Longleftrightarrow\; \ell'_i(y)=\eta(\ell'_i)\quad(1\le i\le r).
\end{align*}
Since the $\ell'_i$ are independent, $y\mapsto(\ell'_1(y),\ldots,\ell'_r(y))$ maps $\F_2^t$ onto $\F_2^r$ and its kernel has dimension $t-r$. Hence the last system has exactly $2^{t-r}$ solutions for every $\eta$. Consequently,
\[|\supp(D)|=|\supp(D_0(W,\eta))|=2^t-2^{t-r}<2^t .\]
By Lemma~\ref{lem:binomial}, $W$ can be chosen in $\binomtwo{t}{r}$ ways. For a given $W$, the values of $\eta$ on a basis may be chosen independently, giving $2^r$ choices. Different pairs $(W,\eta)$ yield different subcodes, since projection recovers $W$ and the unique word above each $\ell$ recovers $\eta(\ell)$. The same count holds when $D_0=\{0\}$, and a nonzero subcode cannot be supported in both individual blocks at once.

\emph{Case 2. Both $D_0$ and $D_1$ are nonzero.}
A nonconstant affine function takes the value one at $2^{t-1}$ points of $\F_2^t$, and the nonzero constant function has weight $2^t$. Taking a nonzero word from each projection gives
\[|\supp(D)|\ge2^{t-1}+2^{t-1}=2^t .\]
When $1\le r\le t$, this bound is strictly larger than $2^t-2^{t-r}$ in Case~1. Hence all the minimizing subcodes of $H'$ are obtained in Case~1 by choosing a block, a subspace $W$ and a functional $\eta$. Restoring the repetitions, we obtain
\begin{align*}
 d_r(H)&=(2^t-2^{t-r})\,\frac{q}{2^{t+1}}=\frac q2\,(1-2^{-r}),\\
 N_r(H)&=2\,\binomtwo{t}{r}\,2^r=2^{r+1}\,\binomtwo{t}{r}.
\end{align*}
For $r=1$ the value is $q/4$ and all minimum words belong to $H$ by definition. For $2\le r\le t$, we have $d_r(H)<q/2$, whereas every $r$-dimensional subcode of $C_{\mathrm{I}}(t)$ outside $H$ has support size at least $q/2$ by Lemma~\ref{lem:outside}. Thus the two expressions above also give $d_r(C_{\mathrm{I}}(t))$ and $N_r(C_{\mathrm{I}}(t))$.

It remains to consider $r=t+1$ when $t\ge2$. In Case~1 the nonzero projection has dimension $t+1=\dim\RM(1,t)$, so it is the whole copy of $\RM(1,t)$ and has support size $2^t$. In Case~2 equality in the bound $|\supp(D)|\ge2^t$ would imply
\[|\supp(D_0)|=|\supp(D_1)|=2^{t-1}.\]
Neither projection could contain $\one$ on its block, since this would give a projected support of size $2^t$. Put $s_i=\dim D_i$ for $i=0,1$. Applying the common-zero calculation in Case~1 to each $D_i$ separately, we would obtain
\[2^t-2^{t-s_i}=2^{t-1}
 \quad\Longleftrightarrow\quad 2^{t-s_i}=2^{t-1}
 \quad\Longleftrightarrow\quad s_i=1.\]
On the other hand, the map $D\longrightarrow D_0\oplus D_1$ taking a word to its two projections is injective, so
\[t+1=\dim D\le\dim D_0+\dim D_1=2,\]
a contradiction to $t\ge2$. Consequently, before repetition the only attaining subcodes are $\RM(1,t)\oplus\{0\}$ and $\{0\}\oplus\RM(1,t)$. Each has support size $2^t$, which becomes $2^t q/2^{t+1}=q/2$ after repetition. Finally, for any $(t+1)$-dimensional subcode $D'$ of $C_{\mathrm{I}}(t)$ with $D'\not\subseteq H$, Lemma~\ref{lem:outside} gives
\[|\supp(D')|\ge\frac{5q}{8}-\frac{q}{2^{t+2}}\ge\frac{5q}{8}-\frac{q}{16}=\frac{9q}{16}>\frac q2.\]
Hence $d_{t+1}(C_{\mathrm{I}}(t))=q/2$ and $N_{t+1}(C_{\mathrm{I}}(t))=2$. This completes the proof of Theorem~\ref{thm:commonGHW}.
\end{proof}

At $t=3$, Theorem~\ref{thm:commonGHW} gives the first three entries for type (I). The reduction to the even-weight code in~\eqref{eq:even} gives the corresponding entries for type (II). Comparing them identifies the first dimension at which the two hierarchies differ.

\begin{theorem}[Three added generators]\label{thm:ghw}
For odd $m\ge9$ and $t=3$, let $\CaseA=C_{\mathrm{I}}(3)$ and let $\CaseB$ be as in~\eqref{eq:typeII}. In each row the entries are $d_r(C)$, $N_r(C)$ for $1\le r\le3$, and $\dim H(C)$ for that code.
\begin{equation}\label{eq:ghwtable}
\begin{array}{c|ccc|ccc|c}
 &d_1&d_2&d_3&N_1&N_2&N_3&\dim H\\ \hline
 \CaseA&q/4&3q/8&7q/16&28&56&16&8\\
 \CaseB&q/4&3q/8&q/2&28&56&70&7
\end{array}
\end{equation}
Consequently no code of the first type is permutation equivalent to a code of the second type, although the two have the same weight enumerator.
\end{theorem}
\begin{proof}
We first consider $\CaseA$. By Lemma~\ref{lem:binomial},
\[\binomtwo{3}{1}=\frac{8-1}{2-1}=7,\qquad
 \binomtwo{3}{2}=\frac{(8-1)(8-2)}{(4-1)(4-2)}=7,\qquad
 \binomtwo{3}{3}=1.\]
Taking $t=3$ and $r=1,2,3$ in Theorem~\ref{thm:commonGHW}, respectively, we obtain
\begin{alignat*}{2}
 d_1(\CaseA)&=\frac q2\,(1-2^{-1})=\frac q4,&\qquad\quad N_1(\CaseA)&=2^2\cdot7=28,\\
 d_2(\CaseA)&=\frac q2\,(1-2^{-2})=\frac{3q}8,&\qquad\quad N_2(\CaseA)&=2^3\cdot7=56,\\
 d_3(\CaseA)&=\frac q2\,(1-2^{-3})=\frac{7q}{16},&\qquad\quad N_3(\CaseA)&=2^4\cdot1=16 .
\end{alignat*}
Moreover, $\dim H(\CaseA)=2\cdot3+2=8$ by Proposition~\ref{prop:spans}. This gives the first row of~\eqref{eq:ghwtable}.

Next, we consider $\CaseB$. By~\eqref{eq:even}, $\HB$ is obtained by repeating each coordinate of $\mathcal E_8$ exactly $q/8$ times. For $1\le r\le3$, let $D$ be any $r$-dimensional subcode of $\mathcal E_8$ and put $I=\supp(D)$, $b=|I|$. All words of $D$ are zero outside $I$, and their coordinates in $I$ satisfy the single equation $\sum_{i\in I}x_i=0$. Since $b\ge1$, the space of solutions has dimension $b-1$. Hence $r\le b-1$ and $|\supp(D)|\ge r+1$.

Conversely, fix any $r+1$ positions. The even-weight words supported on these positions form a space of dimension $(r+1)-1=r$. Each prescribed position occurs in the support, since it can be paired with any other prescribed position to give a word of weight two. Also, an $r$-dimensional subcode supported there must coincide with this space by equality of dimensions. Thus each set of $r+1$ positions gives exactly one attaining subcode. Repetition preserves this correspondence and distinct sets still give distinct supports. Therefore
\[d_r(\HB)=(r+1)\,\frac q8,\qquad N_r(\HB)=\binom8{r+1}\qquad(1\le r\le3).\]
For $r=1$, all minimum words of $\CaseB$ lie in $\HB$. For $r=2,3$, any subcode of the respective dimension outside $\HB$ has support size at least $q/2$ and $9q/16$, respectively, by Lemma~\ref{lem:outside}. Since $3q/8<q/2$ and $q/2<9q/16$, all the minimizing subcodes of $\CaseB$ in these dimensions lie in $\HB$. Consequently,
\begin{align*}
 (d_1(\CaseB),\,d_2(\CaseB),\,d_3(\CaseB))&=(q/4,\,3q/8,\,q/2),\\
 (N_1(\CaseB),\,N_2(\CaseB),\,N_3(\CaseB))&=\left(\binom82,\,\binom83,\,\binom84\right)=(28,\,56,\,70).
\end{align*}
Together with $\dim\HB=7$ from Proposition~\ref{prop:spans}, this gives the second row.

Finally, Corollary~\ref{cor:three} gives $W_{\CaseA}(z)=W_{\CaseB}(z)$. If the two codes were permutation equivalent, the permutation would preserve the support size of every subcode and in particular their third generalized weights would be equal. This contradicts $7q/16<q/2$. The different dimensions of their minimum-word spans also imply inequivalence. This completes the proof of Theorem~\ref{thm:ghw}.
\end{proof}

\begin{samepage}
\begin{remark}[Repeated-coordinate classes]
For $C=\CaseA$ or $\CaseB$, write $i\sim j$ if $c_i=c_j$ for every $c\in H(C)$. The short codes in~\eqref{eq:split} and~\eqref{eq:even} distinguish distinct positions, so the classes have size $q/16$ for $\CaseA$ and $q/8$ for $\CaseB$. Every automorphism of $C$ preserves $H(C)$ and permutes these classes. A $(q-1)$-cycle would preserve the class of its fixed point, forcing its size to be $1$ or $q$. This gives another proof that neither code is equivalent to an extended cyclic code (Proposition~\ref{prop:orbits}).
\end{remark}
\end{samepage}

\subsection{Counting two-dimensional subcodes of smallest possible support}

We now consider all extremal supercodes with $t=3$ and relate their generalized weights to the additive lines counted in Section~\ref{sec:extreme}. The minimum words form seven groups indexed by $K\setminus\{0\}$. In a binary two-dimensional subcode the three nonzero words are $c,d,c+d$ for any basis $c,d$. The intersection sizes computed in Proposition~\ref{prop:J} tell us exactly when all three are minimum words.
\begin{proposition}[Two-dimensional subcodes on $3q/8$ positions]\label{prop:N2}
Let $C$ be any extremal supercode with $t=3$ and odd $m\ge9$. The number of two-dimensional subcodes of support size $3q/8$ is $8\lambda(C)$. In particular, $d_2(C)=3q/8$ when $\lambda(C)>0$, and $d_2(C)>3q/8$ when $\lambda(C)=0$.
\end{proposition}
\begin{proof}
Let $D$ be a two-dimensional subcode of $C$ and let $c,d$ be a basis of $D$. Since $D=\{0,c,d,c+d\}$, Lemma~\ref{lem:support} gives
\[2|\supp(D)|=\wt(c)+\wt(d)+\wt(c+d)\ge3\cdot\frac q4 .\]
Thus $|\supp(D)|\ge3q/8$, and equality holds if and only if all three nonzero words of $D$ have weight $q/4$.

We now count the pairs of distinct minimum words $c,d$ for which $c+d$ is also a minimum word. Each coordinate in $\supp(c)\cap\supp(d)$ contributes two to $\wt(c)+\wt(d)$ and zero to $\wt(c+d)$. Since addition takes the symmetric difference of supports, we have
\begin{align*}
 \wt(c+d)=\wt(c)+\wt(d)-2|\supp(c)\cap\supp(d)|=q/2-2|\supp(c)\cap\supp(d)|.
\end{align*}
Consequently,
\[ \wt(c+d)=q/4\quad\Longleftrightarrow\quad|\supp(c)\cap\supp(d)|=q/8.\]
If $\tau(c)=\tau(d)$, the two distinct fibers in the same partition are disjoint. If the indices are distinct and the two image planes intersect trivially, the supports meet in $q/16$ positions. Neither case gives $q/8$. It remains to consider distinct indices whose image planes intersect in a line. By the proof of Proposition~\ref{prop:J}, for each such pair of indices there are exactly eight pairs of fibers with intersection size $q/8$. Lemma~\ref{lem:line} gives three unordered pairs of indices on each additive line, and each pair determines its line uniquely. Hence there are $8\cdot3\lambda(C)$ qualifying unordered pairs of words.

Each pair spans a two-dimensional subcode of support size $3q/8$. Conversely, in any such subcode all three nonzero words are minimum words, and any two of them form a basis. The three unordered bases $\{c,d\}$, $\{c,c+d\}$ and $\{d,c+d\}$ therefore give exactly three occurrences of that subcode. Dividing by $\binom32=3$, we obtain
\[\bigl|\{\,D\le C:\dim D=2,\enspace |\supp(D)|=3q/8\,\}\bigr|=\frac{8\cdot3\lambda(C)}3=8\lambda(C).\]
For $\lambda(C)>0$ the lower bound is attained and $N_2(C)=8\lambda(C)$. For $\lambda(C)=0$ no subcode attains it, so $d_2(C)>3q/8$. This completes the proof of Proposition~\ref{prop:N2}.
\end{proof}

\subsection{Generalized weights when the representatives fail to add}
Proposition~\ref{prop:N2} leaves the value of $d_2(C)$ open when $\lambda(C)=0$. We settle that case and determine the third generalized weight and its multiplicity for all three values below seven in Theorem~\ref{thm:lines}. In this subsection $m=9$, $t=3$, and $\lambda=\lambda(C)<7$. We continue to write $q=512$ in the formulas so that the individual support contributions are visible. All minimum words in a given nonzero coset have the same polar form, and the four supports in that coset are pairwise disjoint. Recall from Section~\ref{sec:basic} that $\tau:C\to K$ sends $f$ to $\pi(f)+S$ and has kernel $\B$. A word over $a$ means a word $f$ satisfying $\tau(f)=a$.

\begin{theorem}[Second and third generalized weights at the boundary]\label{thm:boundary}
Let $C$ be an extremal code with $m=9$, $t=3$, and $\lambda=\lambda(C)\in\{0,1,2\}$. If $\lambda=1$ or $2$, then
\begin{equation}\label{eq:one-two}
 d_2(C)=3q/8,\quad N_2(C)=8\lambda,\qquad\quad
 d_3(C)=q/2,\quad N_3(C)=
 \begin{cases}2,&\lambda=1,\\20,&\lambda=2.\end{cases}
\end{equation}
If $\lambda=0$, then $d_2(C)=7q/16$ and $N_2(C)=336$. For $j=4,5,6$ let $n_j$ count all unordered triples $\{a,b,c\}$ of distinct nonzero elements of $K$ for which $\dim(E_a+E_b+E_c)=j$. These triples need not be projective lines. Then
\begin{equation}\label{eq:no-line}
 (d_3(C),N_3(C))=
 \begin{cases}
 (9q/16,\enspace 48n_4+32n_5), &n_4+n_5>0,\\
 (37q/64,\enspace 2240), &n_4+n_5=0 .
 \end{cases}
\end{equation}
The second alternative in~\eqref{eq:no-line} is conditional. We do not assert that this configuration of planes occurs.
\end{theorem}

\begin{proof}
We first determine $d_2(C)$ and $N_2(C)$. For $\lambda=1,2$, Proposition~\ref{prop:N2} gives
\[d_2(C)=3q/8,\qquad N_2(C)=8\lambda .\]
Suppose that $\lambda=0$ and let $D$ be any two-dimensional subcode of $C$. By the same proposition, the three nonzero words of $D$ cannot all be minimum words of $C$. According to Lemma~\ref{lem:ranks} and~\eqref{eq:gap}, each nonzero word of weight different from $q/4$ has weight at least $3q/8$. Applying~\eqref{eq:support}, we have
\[|\supp(D)|\ge\frac{2(q/4)+3q/8}{2}=\frac{7q}{16}.\]

Let $a,b$ be any two distinct nonzero indices and choose minimum words $x,y$ over $a,b$, respectively. Since $\lambda=0$, the line $\{a,b,a+b\}$ fails additivity. By Lemma~\ref{lem:line}, $E_a\cap E_b=\{0\}$. Thus the four linear functions defining the two fibers are independent. As in the proof of Proposition~\ref{prop:J}, the four prescribed values have exactly $q/16$ common preimages. It follows that
\begin{align*}
 |\supp(\Span{x,y})|
 &=|\supp(x)\cup\supp(y)|=\frac q4+\frac q4-\frac q{16}=\frac{7q}{16},\\
 \wt(x+y)&=\frac q4+\frac q4-2\cdot\frac q{16}=\frac{3q}{8}.
\end{align*}
This proves that $d_2(C)=7q/16$. Conversely, if $D$ contains at most one minimum word, then
\[|\supp(D)|\ge\frac{q/4+2(3q/8)}{2}=\frac q2>\frac{7q}{16}.\]
Hence a subcode attaining $d_2(C)$ contains exactly two minimum words. Their indices must be different, since two distinct minimum words over the same index have disjoint supports and their union has size $q/2$. Thus the two minimum words are determined by $D$ and form its unique unordered basis consisting of minimum words. Choosing two of the seven indices and then one of the four words over each of them gives
\[N_2(C)=\binom72\cdot4^2=336.\]

Next, we determine $d_3(C)$ and $N_3(C)$. Let $D$ now be a three-dimensional subcode of $C$. For convenience, put
\[A=A_{q/4}(D),\qquad s=\dim\tau(D).\]
Of the seven nonzero words in $D$, precisely $A$ have weight $q/4$ and the other $7-A$ have weight at least $3q/8$. By Lemma~\ref{lem:support},
\begin{equation}\label{eq:ksmall}
 |\supp(D)|\ge \frac{A\cdot(q/4)+(7-A)\,(3q/8)}{4}=\frac{(21-A)q}{32}.
\end{equation}
In particular, if $|\supp(D)|\le q/2$, then $21-A\le16$, so $A\ge5$. When $A=5$, equality at $q/2$ requires that both remaining nonzero words have weight $3q/8$. Also, any five nonzero words in $D$ span $D$, because a proper subspace contains at most $2^2-1=3$ nonzero words.

We will use the number of words of $D$ over a given index. Since $\ker\tau=\B$, the restriction of $\tau$ to $D$ satisfies
\[\ker(\tau\rvert_D)=D\cap\B,\qquad \dim(D\cap\B)=3-s .\]
For $a\in\tau(D)$, choose any $x_a\in D$ satisfying $\tau(x_a)=a$. Then
\[\{\,x\in D:\tau(x)=a\,\}=x_a+(D\cap\B),\]
so each index in $\tau(D)$ has exactly $2^{3-s}$ preimages in $D$. According to the value of $\lambda$, we consider the following two cases.

\emph{Case 1. $\lambda=1$ or $2$.}
We show that every three-dimensional subcode with support size at most $q/2$ has support size exactly $q/2$, and count all such subcodes. Suppose that $|\supp(D)|\le q/2$. Then $A\ge5$ by~\eqref{eq:ksmall}. We distinguish the possible dimensions $s$ of $\tau(D)$.

\emph{Subcase 1.1. $s=0$ or $1$.}
In this case $|D\cap\B|=2^{3-s}\ge4$. By Proposition~\ref{prop:base} and Lemma~\ref{lem:coset}, every nonzero word in $\B$ has weight at least $q/2-2h>q/4$. Thus none of the words in $D\cap\B$ is a minimum word of $C$. Consequently,
\[A\le |D|-|D\cap\B|\le8-4=4,\qquad|\supp(D)|\ge17q/32>q/2,\]
a contradiction.

\emph{Subcase 1.2. $s=2$.}
Write $D\cap\B=\{0,w\}$ with $w\ne0$ and $\tau(D)=\{0,a,b,a+b\}$. Over each nonzero index of $\tau(D)$ the two preimages in $D$ are of the form $x$ and $x+w$. Neither $0$ nor $w$ is a minimum word, so $5\le A\le6$. Since there are only three nonzero indices, some index has two minimum words. These two words have disjoint supports and sum to $w$. Hence
\[\wt(w)=q/4+q/4=q/2.\]
If $A=5$, the nonzero word other than $w$ and the five minimum words has weight at least $3q/8$. This gives
\[|\supp(D)|\ge\frac{5(q/4)+q/2+3q/8}{4}=\frac{17q}{32}>\frac q2,\]
which is impossible. Therefore $A=6$, and
\[|\supp(D)|=\frac{6(q/4)+q/2}{4}=\frac q2.\]

We now count the subcodes in this subcase. Both words over each of $a,b,a+b$ are minimum words. If $x,y\in D$ lie over $a,b$, respectively, then $x+y$ lies over $a+b$ and is also a minimum word. Applying $\pi$ and using the uniqueness of the rank-two representatives, we obtain
\[R_{a+b}=\pi(x+y)=\pi(x)+\pi(y)=R_a+R_b .\]
Hence the three indices form an additive line. Fix such a line. By Lemma~\ref{lem:line}, $E_a$ and $E_b$ meet in a one-dimensional subspace. Let $u$ be its nonzero element and choose $v,z$ such that $E_a=\Span{u,v}$ and $E_b=\Span{u,z}$. Since the planes are distinct, $u,v,z$ are independent. Thus
\[R_a=[u,v],\qquad R_b=[u,z],\qquad R_{a+b}=[u,v+z].\]

We first determine $w$. In each of the three partitions the two selected fibers are disjoint, and the sum of their indicators is $w$. Therefore their union is $\supp(w)$ in all three partitions. To describe such a union, take two distinct labels $p,p'\in\F_2^2$ of fibers in one partition. These points form the affine line $p+\Span{p+p'}$. A nonzero linear functional $\ell$ on $\F_2^2$ with kernel $\Span{p+p'}$ defines this line by $\ell(y)=\ell(p)$. Its indicator is $1+\ell(y)+\ell(p)$. Substituting the two linear functions defining the partition for $y$, we see that $w$ is affine with nonzero linear part belonging to the corresponding image plane. Applying this observation to the first two partitions shows that the linear part belongs to $E_a\cap E_b=\Span{u}$. Over $\F_2$ the only nonzero possibility is $u$. Hence $w=u$ or $w=u+\one$, and both choices belong to $\A$.

For a fixed choice of $w$, the set $\supp(w)$ is the half of $V$ on which $u$ takes a prescribed value. The two fibers in each partition whose union is this half are now uniquely determined. Their indicators are
\[\begin{array}{c|cc}
 \text{index}&\multicolumn{2}{c}{\text{minimum words in }D}\\ \hline
 a   &wv     &w(v+\one)\\
 b   &wz     &w(z+\one)\\
 a+b &w(v+z) &w(v+z+\one).
 \end{array}\]
Consequently any subcode in this subcase must be $\Span{w,wv,wz}$.

Conversely, for either $w=u$ or $w=u+\one$, put $D_w=\Span{w,wv,wz}$. We have $w\in\A$, $\pi(wv)=R_a$ and $\pi(wz)=R_b$. The last two forms belong to $T=\pi(C)$, so $wv,wz\in C$ since $\ker\pi=\A\subseteq C$. Hence $D_w\le C$ and $\tau(D_w)=\Span{a,b}$. The independence of $u,v,z$ implies that each of the four assignments to $(v,z)$ occurs $q/8$ times on $\supp(w)$. If $\alpha w+\beta wv+\gamma wz=0$, restriction to this half gives
\[\alpha+\beta v(x)+\gamma z(x)=0\qquad(x\in\supp(w)).\]
Taking $(v(x),z(x))=(0,0),(1,0),(0,1)$ successively gives $\alpha=\beta=\gamma=0$. Thus $\dim D_w=3$. Each of the six displayed products is one for two of the four assignments on $\supp(w)$ and zero outside this half. Its weight is therefore $2(q/8)=q/4$. Together with $w$, these are the seven nonzero words of $D_w$, and $|\supp(D_w)|=\wt(w)=q/2$.

The two choices of $w$ give distinct supports. Subcodes obtained from different additive lines have different images under $\tau$. Conversely, the line and the choice of $w$ determine all six minimum words, as shown above. Thus Subcase~1.2 gives exactly $2\lambda$ subcodes. In particular, as $\lambda>0$, we have $d_3(C)\le q/2$.

\emph{Subcase 1.3. $s=3$.}
In this case $\tau|_D:D\to K$ is an isomorphism. Denote the unique word of $D$ over $i\in K$ by $x_i$ and put
\[I=\{\,i\in K\setminus\{0\}:\wt(x_i)=q/4\,\}.\]
Then $|I|=A$. For every line $\{i,j,i+j\}$ contained in $I$, linearity and injectivity of $\tau|_D$ give $x_i+x_j=x_{i+j}$. Since these three words have minimum weight, applying $\pi$ yields
\[R_i+R_j=\pi(x_i)+\pi(x_j)=\pi(x_{i+j})=R_{i+j}.\]
Thus every line contained in $I$ is additive.

Suppose that $A\ge6$. At most one of the seven points is missing from $I$. As each point belongs to three lines, at least $7-3=4$ lines lie entirely in $I$, a contradiction to $\lambda\le2$. Hence $A=5$. The two missing points each lie on three lines, and precisely one line contains both. The number of lines contained in $I$ is therefore
\[7-(3+3-1)=2.\]
This forces $\lambda=2$. The two additive lines have one common point and their union has $3+3-1=5$ points. As both lie in $I$, their union is exactly $I$.

We next determine how many subcodes arise from these two lines. Denote the common point by $a$ and choose $b$ on the first line and $c$ on the second, both different from $a$. Fix these choices throughout the count. Since $c\notin\Span{a,b}$, the indices $a,b,c$ form a basis of $K$, and
\[I=\{a,\,b,\,a+b,\,c,\,a+c\}.\]
Choose a minimum word $x$ over $a$. There are four choices. For a minimum word $y$ over $b$, the word $x+y$ is minimum precisely when $|\supp(x)\cap\supp(y)|=q/8$. By Case~3 in the proof of Proposition~\ref{prop:J}, exactly two of the four choices of $y$ satisfy this condition. For the same fixed $x$, exactly two minimum words $z$ over $c$ give a minimum word $x+z$. This choice depends only on $x$ and the second line, and can be made independently of $y$.

Let $D=\Span{x,y,z}$ for any such choice. The three words are independent since their images $a,b,c$ are independent. Five nonzero words of $D$ are already known to be minimum words, namely
\[x,\quad y,\quad x+y,\quad z,\quad x+z.\]
The two remaining words are $y+z$ and $(x+y)+z$. The line through $b,c$ and the line through $a+b,c$ are both different from the two additive lines. By Lemma~\ref{lem:line} and Case~2 in the proof of Proposition~\ref{prop:J}, the two minimum supports in each of these sums intersect in $q/16$ positions. Therefore
\[\wt(y+z)=\wt((x+y)+z)=\frac q4+\frac q4-2\cdot\frac q{16}=\frac{3q}{8}.\]
This verifies that every choice above gives exactly five minimum words. By~\eqref{eq:support},
\[|\supp(D)|=\frac{5(q/4)+2(3q/8)}4=\frac q2.\]
Conversely, every subcode in this subcase must have the set $I$ of minimum indices just determined. Its unique words above the fixed indices $a,b,c$ recover $x,y,z$ and satisfy the two intersection conditions. Thus each subcode occurs exactly once. We obtain $4\cdot2\cdot2=16$ subcodes if $\lambda=2$ and none if $\lambda=1$.

From Subcases~1.1--1.3, every three-dimensional subcode of support size at most $q/2$ has support size $q/2$, and Subcase~1.2 gives at least one such subcode. The images in Subcases~1.2 and~1.3 have different dimensions, so the two counts can be added. Hence
\[d_3(C)=q/2,\qquad
 N_3(C)=
 \begin{cases}
 2\cdot1=2,&\lambda=1,\\
 2\cdot2+16=20,&\lambda=2.
 \end{cases}\]
Together with the calculation for dimension two, this proves~\eqref{eq:one-two}.

\emph{Case 2. $\lambda=0$.}
We first show that $A\le3$. By Proposition~\ref{prop:J} and its proof, two distinct minimum supports are disjoint when their indices agree and meet in $q/16$ positions otherwise. In particular their intersection size is at most $q/16$. If three distinct minimum words were dependent, their sum would be zero, since any two distinct nonzero binary words are independent. The span of the three words would then be two-dimensional and all its nonzero words would have weight $q/4$. By~\eqref{eq:support} its support size would be $3q/8$, contrary to Proposition~\ref{prop:N2} for $\lambda=0$.

Suppose that $D$ contains four distinct minimum words $x_1,x_2,x_3,x_4$. Since $\dim D=3$, they are dependent. By the independence of every triple, the only possible relation is $x_1+x_2+x_3+x_4=0$. Put $\Omega_i=\supp(x_i)$ for $1\le i\le4$. At every position of $\Omega_1$ at least one of $x_2,x_3,x_4$ must be nonzero. Consequently,
\[\frac q4=|\Omega_1|
 =\bigl|(\Omega_1\cap \Omega_2)\cup(\Omega_1\cap \Omega_3)\cup(\Omega_1\cap \Omega_4)\bigr|
 \le\sum_{i=2}^4|\Omega_1\cap \Omega_i|\le\frac{3q}{16},\]
a contradiction. Thus a three-dimensional subcode contains at most three minimum words.

If $A\le2$, it follows from~\eqref{eq:ksmall} that $|\supp(D)|\ge19q/32$. If $A=3$, the three minimum words form a basis of $D$. Write their supports as $\Omega_1,\Omega_2,\Omega_3$. A coordinate is zero on every word of $D$ if and only if it is zero on each basis word. Hence $\supp(D)=\Omega_1\cup \Omega_2\cup \Omega_3$. When two indices agree, say the first two, $\Omega_1\cap \Omega_2=\varnothing$ and
\[ |\supp(D)|\ge |\Omega_1|+|\Omega_2|+|\Omega_3|-|\Omega_1\cap \Omega_3|-|\Omega_2\cap \Omega_3|
 \ge\frac{3q}{4}-\frac{2q}{16}=\frac{5q}{8}.\]
Both $19q/32=38q/64$ and $5q/8=40q/64$ are greater than $37q/64$. We will show that for any three distinct nonzero indices one can choose three fibers whose union has size at most $37q/64$. This will exclude both of the preceding possibilities for a minimizing subcode.

Fix an unordered triple $\{a,b,c\}$ of distinct nonzero indices. We use all such triples, including those which are not projective lines. Since $E_a\cap E_b=\{0\}$ and each $E_i$ is two-dimensional, we have
\[4=\dim(E_a+E_b)\le j\mathrel{\mathop{:}\!=}\dim(E_a+E_b+E_c)\le6.\]
Thus $n_4+n_5+n_6=\binom73=35$. Fix an ordering of the three indices and a basis $u_i,v_i$ of each $E_i$, $i\in\{a,b,c\}$. Consider the linear map
\[\Phi\colon V\longrightarrow\F_2^6,\qquad x\longmapsto (u_a(x),v_a(x),\;u_b(x),v_b(x),\;u_c(x),v_c(x)).\]
Its row space is $E_a+E_b+E_c$, so $\rank\Phi=j$, $|\im\Phi|=2^j$ and $|\ker\Phi|=2^{m-j}=q/2^j$. A choice of one fiber in each of the three partitions prescribes a label $\xi\in\F_2^6$. Conversely every $\xi$ gives one such choice, since each of the three pairs of linear functions maps $V$ onto $\F_2^2$. There are $4^3=64$ choices in all.

Denote the three chosen fibers by $\Omega_a,\Omega_b,\Omega_c$. Their triple intersection is $\Phi^{-1}(\xi)$, which is empty if $\xi\notin\im\Phi$ and is a translate of $\ker\Phi$ otherwise. All three pairwise intersections have size $q/16$ since $\lambda=0$ and the indices are distinct. The three indicators form a basis of their span $D$ by the independence proved above. By inclusion-exclusion,
\begin{align*}
 |\supp(D)|
 &=|\Omega_a|+|\Omega_b|+|\Omega_c|
   -|\Omega_a\cap \Omega_b|-|\Omega_a\cap \Omega_c|-|\Omega_b\cap \Omega_c|
   +|\Omega_a\cap \Omega_b\cap \Omega_c|\\
 &=\frac{3q}{4}-\frac{3q}{16}+|\Phi^{-1}(\xi)|\\
 &=\begin{cases}
 9q/16,&\xi\notin\im\Phi,\\
 9q/16+q/2^j,&\xi\in\im\Phi .
 \end{cases}
\end{align*}
We calculate the number of choices for the three possible values of $j$.

If $j=4$, exactly $2^4=16$ labels occur in the image of $\Phi$. The other $64-16=48$ labels give empty triple intersections and support size $9q/16$. For each of the $16$ labels in the image the support size is $9q/16+q/16=5q/8$.

If $j=5$, exactly $2^5=32$ labels occur in the image. The other $64-32=32$ labels give support size $9q/16$, and each label in the image gives support size $9q/16+q/32=19q/32$.

If $j=6$, the map is onto. All $64$ labels give triple intersections of size $q/64$, and hence each choice has support size $9q/16+q/64=37q/64$.

Thus every triple of distinct indices admits a choice with support size at most $37q/64$, as asserted. If $n_4+n_5>0$, the least size is $9q/16$ and the number of choices attaining it is $48n_4+32n_5$. If $n_4+n_5=0$, then $n_6=35$, and the least size is $37q/64$. In this case all $\binom73\cdot64=2240$ choices attain it.

It remains to check that the counts are counts of distinct subcodes. We have shown that each of these subcodes contains exactly three minimum words. Hence the subcode determines its unordered triple of minimum words, which in turn determines the three indices and the selected fiber at each index. Conversely, these data determine the three words and their span. Since the index triples were unordered and we fixed only one ordering for writing $\Phi$, there is no additional factor for the ordering of a basis. This proves both alternatives in~\eqref{eq:no-line}. The calculation in the second alternative is conditional on $n_4+n_5=0$ and does not require the existence of such a configuration. This completes the proof of Theorem~\ref{thm:boundary}.
\end{proof}

We next give examples for each possible value of $\lambda$ and evaluate~\eqref{eq:no-line} for those with $\lambda=0$.

\section{Numerical Examples and the Exceptional Case}\label{sec:examples}
For extremal codes with $t=3$, the weight distributions at lengths $512$ and $2048$ follow from the same moment equations. The two lengths differ in the behavior of the rank-two representatives. At length $2048$ they must add, whereas at length $512$ all four values of $\lambda$ occur. We give eleven pairwise inequivalent codes at length $512$ and distinguish them by the pair $(\dim H,J)$.

\subsection{The first two lengths for three added generators}
For an extremal code $C$ with $t=3$, we have $L=8$ and $A_{q/4}(C)=28$. Substitution in~\eqref{eq:ps} gives
\[P_1=4(q^3-q),\qquad\quad P_2=\frac{q^2(96q-75)}{16},\qquad\quad P_3=\frac{1897q^3-3840q^2+2048q}{128}.\]
Equations~\eqref{eq:inverse} and~\eqref{eq:total} then give the frequencies in Table~\ref{tab:numeric}.

\begin{example}[Length $512$]\label{ex:nine}
For $m=9$ we have $q=512$, $h=16$ and $M=2^{31}$. The three moments are
\[(P_1,P_2,P_3)=(536\,868\,864,\quad 804\,077\,568,\quad 1\,981\,292\,544).\]
For example, the frequency at each of the weights $256\pm64$ is
\[X_4=\frac{P_3-5P_2+4P_1}{2880}=\frac{108\,380\,160}{2880}=37\,632.\]
Both $\CaseA$ and $\CaseB$ have parameters $[512,31,128]_2$ and dual distance eight. Their third generalized weights are $224$ and $256$, respectively.
\end{example}

\begin{example}[Length $2048$]\label{ex:eleven}
For $m=11$ we have $q=2048$, $h=32$ and $M=2^{37}$. Now
\[(P_1,P_2,P_3)=(34\,359\,730\,176,\quad 51\,519\,946\,752,\quad 127\,179\,718\,656).\]
The frequency at each of the weights $1024\pm128$ is $X_4=7\cdot512\cdot680=2\,437\,120$. Both constructions give $[2048,37,512]_2$ codes with third generalized weights $896$ and $1024$, respectively. The minimum nonzero rank in $S$ is now eight, so Theorem~\ref{thm:converse} places every extremal code with this increment in one of the two families.
\end{example}
\begin{table}[!ht]
\centering
\caption{Weight distributions for $t=3$. The frequency in a row applies separately to both weights when two are listed.}\label{tab:numeric}
\begin{tabular}{@{}lr@{\hskip 4em}lr@{}}
\toprule
\multicolumn{2}{c}{$m=9$} & \multicolumn{2}{c}{$m=11$}\\
\cmidrule(r){1-2}\cmidrule(l){3-4}
Weight & Frequency & Weight & Frequency\\
\midrule
$0,\ 512$&$1$&$0,\ 2048$&$1$\\
$128,\ 384$&$28$&$512,\ 1536$&$28$\\
$192,\ 320$&$37\,632$&$896,\ 1152$&$2\,437\,120$\\
$224,\ 288$&$21\,514\,752$&$960,\ 1088$&$1\,381\,275\,648$\\
$240,\ 272$&$450\,207\,744$&$992,\ 1056$&$28\,795\,633\,664$\\
$256$&$1\,203\,963\,334$&$1024$&$77\,080\,260\,550$\\
\bottomrule
\end{tabular}
\end{table}

\subsection{Generators at length 512}
For the remainder of this section, $m=9$ and $t=3$. The minimum nonzero rank in $S$ drops to six, so the bound $\rank\Delta(a,b)\le6$ no longer forces additivity.

To specify all eleven sets of generators in a common basis, let $\theta$ be a root of $g(X)=X^9+X^4+1$ over $\F_2$. Appendix~\ref{app:cert} verifies that $g$ is irreducible. We use the polynomial basis
\begin{equation}\label{eq:field}
 \F_{512}=\F_2[\theta],\qquad \theta^9+\theta^4+1=0,\qquad e_i=\theta^i\quad(0\le i\le8).
\end{equation}
For a nonnegative integer $a$, write $a[i]$ for its bit in position $i$, counting from $0$ at the least significant bit. A nine-bit label $a=\sum_{i=0}^8 a[i]2^i$ specifies both a field element $\overline a$ and a coordinate functional $L_a$ by
\begin{equation}\label{eq:mask}
 \overline a=\sum_{i=0}^8 a[i]\,\theta^i,\qquad L_a(x)=\sum_{i=0}^8 a[i]\,x_i,\qquad x=\sum_{i=0}^8 x_i\,\theta^i.
\end{equation}
In particular, $L_a(e_i)=a[i]$. In general $L_a$ differs from the trace functional with coefficient $\overline a$. For integer labels, $\oplus$ denotes bitwise addition modulo two, so $\overline{a\oplus b}=\overline a+\overline b$ and $L_{a\oplus b}=L_a+L_b$.

A pair $(u,v)$ with $0<u<v<512$ specifies the pointwise product $P(u,v)=L_uL_v$. Its polar form $D(u,v)=[L_u,L_v]$ has rank two, since $L_u,L_v$ are distinct nonzero linear functions over $\F_2$. Each row of Table~\ref{tab:examples} gives three such pairs and defines the code
\begin{equation}\label{eq:three-products}
 C=\B+\Span{P(u_1,v_1),\,P(u_2,v_2),\,P(u_4,v_4)},\qquad G_i=D(u_i,v_i)\quad(i=1,2,4).
\end{equation}
The labels $1,2,4$ represent the three binary unit vectors. For $0\le j\le7$, write $G_j=j[0]G_1+j[1]G_2+j[2]G_4$. Thus $G_0=0$ and $G_i+G_j=G_{i\oplus j}$. For $j=1,2,4$, the form $G_j$ already has rank two. For $j=3,5,6,7$, we seek $R_j\in G_j+S$ of rank two. It may differ from $G_j$.

Once we find these four representatives, we can use all seven forms to prove extremality and distinguish the codes.

\subsection{Eleven inequivalent codes}
The columns $s_C,p_C$ in Table~\ref{tab:examples} are the dimensions in Lemma~\ref{lem:H}.
\begin{theorem}[Eleven extremal supercodes at length $512$]\label{thm:eleven}
With $m=9$ and $t=3$, the rows of Table~\ref{tab:examples} define eleven pairwise permutation-inequivalent $[512,31,128]_2$ codes. All are extremal, have dual distance eight, and have the weight distribution in Example~\ref{ex:nine}. Rows 3 through 11 are not permutation equivalent to any code of type (I) or (II) at $t=3$ in~\eqref{eq:typeI} and~\eqref{eq:typeII}. All four values of~\eqref{eq:J} occur.
\end{theorem}

\begin{table}[!ht]
\centering
\caption{Generators and invariants at length $512$. A triple $abc$ denotes the line $\{a,b,c\}$ on which the representatives add.}\label{tab:examples}
\setlength{\tabcolsep}{6pt}
\begin{tabular}{@{}rccc rrrrr l@{}}
\toprule
Row & $(u_1,v_1)$ & $(u_2,v_2)$ & $(u_4,v_4)$ & $s_C$ & $p_C$ & $\dim H$ & $\lambda$ & $J$ & Additive lines\\
\midrule
1 & $(1,2)$ & $(1,4)$ & $(2,4)$ & 3 & 3 & 7 & 7 & 210 & all \\
2 & $(1,2)$ & $(1,4)$ & $(1,8)$ & 3 & 4 & 8 & 7 & 210 & all \\
3 & $(117,266)$ & $(160,266)$ & $(59,479)$ & 5 & 6 & 12 & 2 & 90 & $123,\,347$ \\
4 & $(137,335)$ & $(130,351)$ & $(5,401)$ & 5 & 7 & 13 & 2 & 90 & $167,\,356$ \\
5 & $(114,279)$ & $(43,415)$ & $(68,316)$ & 6 & 6 & 13 & 1 & 66 & $167$ \\
6 & $(89,137)$ & $(115,150)$ & $(199,366)$ & 5 & 8 & 14 & 2 & 90 & $257,\,356$ \\
7 & $(183,383)$ & $(49,474)$ & $(35,385)$ & 6 & 7 & 14 & 1 & 66 & $347$ \\
8 & $(109,190)$ & $(11,467)$ & $(37,472)$ & 6 & 8 & 15 & 1 & 66 & $246$ \\
9 & $(137,382)$ & $(84,403)$ & $(44,260)$ & 6 & 9 & 16 & 1 & 66 & $356$ \\
10 & $(40,274)$ & $(106,139)$ & $(91,388)$ & 7 & 8 & 16 & 0 & 42 & none \\
11 & $(126,295)$ & $(20,290)$ & $(233,339)$ & 7 & 9 & 17 & 0 & 42 & none \\
\bottomrule
\end{tabular}
\end{table}

\begin{proof}
Fix a row of Table~\ref{tab:examples}. For $j=1,2,4$ put $R_j=G_j$. For $j\in\{3,5,6,7\}$, take $(u,v,b,c)$ from column $j$ of the corresponding row in Table~\ref{tab:cert}. Then
\begin{equation}\label{eq:cert}
 R_j\mathrel{\mathop{:}\!=}D(u,v)=G_j+B_{\overline b,\,\overline c}.
\end{equation}
Appendix~\ref{app:cert} verifies these identities on all $36$ pairs $(e_i,e_k)$ with $i<k$. Since $0<u<v<512$ in each entry, all seven forms satisfy
\[R_j+G_j\in S,\qquad \rank R_j=2 .\]
If the classes of $G_1,G_2,G_4$ were dependent modulo $S$, some $G_j$ with $j\ne0$ would lie in $S$. Then $R_j$ would also lie in $S$, contradicting the minimum nonzero rank $m-3=6$ in Proposition~\ref{prop:base}. Thus the products in~\eqref{eq:three-products} are independent modulo $\B$ by~\eqref{eq:quotient}, and the seven $R_j$ represent the seven distinct nonzero cosets. We henceforth identify the label $j$ with $G_j+S\in K$ and write $E_j=\im\rho_{R_j}$. Theorems~\ref{thm:dual} and~\ref{thm:bound} give
\[\dim C=3\cdot9+1+3=31,\qquad d(C)=512/4=128,\qquad A_{128}(C)=4(2^3-1)=28,\qquad d(C^\perp)=8.\]
Each code is therefore extremal, and Theorem~\ref{thm:distribution} gives the common weight distribution in Example~\ref{ex:nine}.

To distinguish the codes, we compute two permutation invariants from the same seven forms. For each $R_j$, list the $36$ entries above the diagonal of its matrix as one row of $M_1$. For $R_j=D(u,v)$, take the nine-bit vectors of $u$ and $v$ as two rows of $M_2$. These rows represent the generators of $U_C$ and $P_C$, respectively. Lemma~\ref{lem:H} gives
\[s_C=\rank M_1,\quad p_C=\rank M_2,\qquad\quad \dim H=1+\rank M_1+\rank M_2.\]
On a line $\{i,j,k\}$ the corresponding three rows of $M_1$ sum to zero precisely when the line is additive. Counting these lines and applying Proposition~\ref{prop:J} gives $J=42+24\lambda$. Appendix~\ref{app:invariants} details the calculation for row~3, where $R_1+R_4+R_5$ has rank six.

To compare the rows, group them according to $J$. Substituting the calculated ranks into $\dim H=1+s_C+p_C$, we obtain
\[\begin{array}{c|c|c}
 J&\text{rows of Table~\ref{tab:examples}}&\dim H\text{ in the same order}\\ \hline
 210&1,2&7,8\\
 90&3,4,6&12,13,14\\
 66&5,7,8,9&13,14,15,16\\
 42&10,11&16,17
 \end{array}\]
The dimensions in each group are distinct. Since a coordinate permutation preserves the span of the minimum words up to permutation and preserves disjointness of their supports, equivalent codes must have the same pair $(\dim H,J)$, even if the permutation moves $\B$. No two rows have the same pair. Thus the eleven codes are pairwise permutation inequivalent.

Finally, $L_1,L_2,L_4,L_8$ are the independent coordinate functions $x_0,x_1,x_2,x_3$, respectively. Substituting the first two rows into~\eqref{eq:three-products} gives type (II) in row~1 and type (I) in row~2. For $t=3$, Proposition~\ref{prop:spans} gives $\dim H=7$ or $8$ for any code of these types. Each of rows~3 through~11 has $\dim H\ge12$ and therefore cannot be equivalent to either type. Rows~1, 3, 5 and~10 realize $J=210,90,66,42$, respectively. This completes the proof of Theorem~\ref{thm:eleven}.
\end{proof}

\subsection{Generalized weights of the eleven codes}
Theorem~\ref{thm:eleven} gives at least eleven permutation equivalence classes with the weight distribution of Example~\ref{ex:nine}. How many of these classes can we distinguish using only $d_2,d_3$ and their multiplicities?

Table~\ref{tab:ghw9} gives the six distinct quadruples $(d_2,N_2,d_3,N_3)$. The first two rows follow from Theorem~\ref{thm:ghw}. For rows~3 through~9 of Table~\ref{tab:examples}, equation~\eqref{eq:one-two} gives $d_3=256$ throughout. Exactly $20$ three-dimensional subcodes attain this value when $\lambda=2$, and only two do so when $\lambda=1$.

\begin{table}[!ht]
\centering
\caption{Generalized weights and numbers of attaining subcodes for the rows of Table~\ref{tab:examples}.}\label{tab:ghw9}
\begin{tabular}{@{}lrrrrr@{}}
\toprule
Rows & $\lambda$ & $d_2$ & $N_2$ & $d_3$ & $N_3$\\
\midrule
1 & 7 & 192 & 56 & 256 & 70\\
2 & 7 & 192 & 56 & 224 & 16\\
3, 4, 6 & 2 & 192 & 16 & 256 & 20\\
5, 7, 8, 9 & 1 & 192 & 8 & 256 & 2\\
10 & 0 & 224 & 336 & 288 & 64\\
11 & 0 & 224 & 336 & 288 & 32\\
\bottomrule
\end{tabular}
\end{table}

Rows~10 and~11 both have $\lambda=0$. To apply~\eqref{eq:no-line}, we compute $\dim(E_a+E_b+E_c)$ for each of the $\binom73=35$ triples $\{a,b,c\}$ of distinct indices. Write $abc$ for $\{a,b,c\}$. The only triples of rank five are $236$ and $157$ in row~10 and $156$ in row~11. All other triples have rank six. Appendix~\ref{app:invariants} gives the calculation for $236$. Thus $(n_4,n_5,n_6)$ equals $(0,2,33)$ in row~10 and $(0,1,34)$ in row~11. By~\eqref{eq:no-line},
\[d_3=288\quad\text{in both rows},\qquad
 N_3=\begin{cases}
 64,&\text{row 10},\\
 32,&\text{row 11}.
 \end{cases}\]
Thus $N_3$ distinguishes rows~10 and~11 even though their first three generalized weights agree. Within each of the groups $\{3,4,6\}$ and $\{5,7,8,9\}$, all four entries coincide, but the dimensions of the minimum-word spans are distinct.

The appendices show how to verify Tables~\ref{tab:examples} and~\ref{tab:ghw9} from the generator pairs. Appendix~\ref{app:cert} checks the coset representatives, and Appendix~\ref{app:invariants} illustrates the calculations for rows~3 and~10. Appendix~\ref{app:reproduce} gives independent checks of the weight distributions and support counts.

\section{Conclusion}\label{sec:conclusion}
For the supercodes in~\eqref{eq:interval}, we have obtained the bound $A_{q/4}(C)\le4(2^t-1)$.
Equality holds precisely when each nonzero coset of $\B$ in $C$ contains four words of weight $q/4$, all with the same rank-two polar form.
For fixed odd $m\ge9$ and $t\ge1$, this determines the entire weight distribution.
The restrictions on polar ranks leave only three unknown multiplicities, one for each of three complementary pairs of weights.
We recover them from the second, fourth and sixth central moments.
If $m\nmid t$, the count at weight $q/4$ alone rules out this distribution for any extended binary cyclic code.

For odd $m\ge11$, the rank-two representatives are additive, so the two constructions given in this paper yield all extremal supercodes.
In type~(I), the products adjoined to $\B$ share a common linear factor. In type~(II), we adjoin the three pairwise products of three independent linear functions, so $t=3$. For $t=3$ and every odd $m\ge9$, both constructions give $d_2=3q/8$. Their weight hierarchies first differ at $d_3$, which is $7q/16$ for type~(I) and $q/2$ for type~(II).

At length $512$, additivity can fail. For $t=3$, the number $\lambda$ of additive lines in the Fano plane takes precisely the values $0$, $1$, $2$ and $7$. Even $d_2$ can vary among codes with the same weight distribution. It is $192$ if there is an additive line and $224$ otherwise.
The eleven codes in Table~\ref{tab:examples} give six distinct quadruples $(d_2,N_2,d_3,N_3)$. The dimension of the minimum-word span and the number of disjoint pairs of minimum-weight supports together distinguish all eleven.

The classification of extremal supercodes up to coordinate permutation remains open. For a fixed BCH trace code $\B$, which choices of linear functions in~\eqref{eq:typeI} yield equivalent supercodes? At $m=9$ and $t=3$, does there exist an extremal code with $\lambda=0$ for which any three distinct image planes span a six-dimensional space? By~\eqref{eq:no-line}, such a code would have $d_3=296$.
More generally, when $m=9$, which three-dimensional subspaces of $\Alt(V)/S$ admit a rank-two representative for each nonzero element?
Classifying these subspaces and comparing the resulting codes under arbitrary coordinate permutations would determine whether the eleven examples exhaust all equivalence classes.

\clearpage
\appendices

\section{Field Arithmetic and Verification of the Certificates}\label{app:cert}
For each of the eleven codes in Table~\ref{tab:examples}, the generators give rank-two representatives for $j=1,2,4$. Table~\ref{tab:cert} supplies the four remaining representatives and the coefficients needed to check~\eqref{eq:cert}. We use the labels in~\eqref{eq:mask} throughout.

\begin{table}[!ht]
\centering
\caption{Certificates for the four remaining cosets. Each entry is $(u,v,b,c)$ in the notation of~\eqref{eq:cert}.}\label{tab:cert}
\setlength{\tabcolsep}{6pt}
\begin{tabular}{@{}rcccc@{}}
\toprule
Row & $j=3$ & $j=5$ & $j=6$ & $j=7$\\
\midrule
1 & $(1,6,0,0)$ & $(2,5,0,0)$ & $(3,4,0,0)$ & $(3,5,0,0)$ \\
2 & $(1,6,0,0)$ & $(1,10,0,0)$ & $(1,12,0,0)$ & $(1,14,0,0)$ \\
3 & $(213,266,0,0)$ & $(19,109,54,44)$ & $(205,343,25,499)$ & $(238,305,0,0)$ \\
4 & $(19,269,363,333)$ & $(203,286,284,471)$ & $(216,286,119,154)$ & $(81,407,119,154)$ \\
5 & $(127,425,264,230)$ & $(193,305,430,477)$ & $(114,174,14,422)$ & $(114,441,14,422)$ \\
6 & $(40,411,147,200)$ & $(40,91,403,205)$ & $(40,448,256,5)$ & $(115,190,403,205)$ \\
7 & $(39,389,249,145)$ & $(67,432,114,300)$ & $(197,306,96,488)$ & $(4,418,249,145)$ \\
8 & $(86,277,45,264)$ & $(94,261,30,292)$ & $(46,472,0,0)$ & $(24,195,193,78)$ \\
9 & $(101,187,10,165)$ & $(222,352,319,110)$ & $(222,261,309,203)$ & $(35,466,22,352)$ \\
10 & $(54,217,194,182)$ & $(119,440,360,397)$ & $(82,280,379,389)$ & $(221,291,197,382)$ \\
11 & $(41,271,65,34)$ & $(93,422,470,45)$ & $(76,162,78,474)$ & $(77,131,280,323)$ \\
\bottomrule
\end{tabular}
\end{table}

\emph{Irreducibility.} To evaluate the trace term in~\eqref{eq:cert}, we first justify the field representation in~\eqref{eq:field}. Let $g=X^9+X^4+1$. In $\F_2[X]/(g)$, repeated squaring starting with $X$ and reduction by $X^{9+i}\equiv X^{4+i}+X^i$ give the labels
\[4,\enspace 16,\enspace 256,\enspace 196,\enspace 169,\enspace 82,\enspace 396,\enspace 165,\enspace 2\]
for $X^{2^i}\bmod g$ in order of increasing $i$ from $1$ to $9$.
For example $X^{16}\equiv X^{11}+X^7\equiv X^7+X^6+X^2$, with label $196$. The last residue shows that $g$ divides $X^{512}+X$. By Lemma~\ref{lem:polyd} this polynomial is square-free and its irreducible factors have degrees dividing nine. Factors of degree one or three would divide $X^8+X$. Reducing $g$ modulo $X^8+X$ gives $X^4+X^2+1=(X^2+X+1)^2$, while the remainder of $X^8+X$ modulo $X^2+X+1$ is one. Hence the gcd is one. Indeed, modulo $X^2+X+1$ we have $X^3\equiv1$, so $X^8+X\equiv X^2+X\equiv1$. The only remaining possible factor degree is nine, and $\deg g=9$ leaves room for just one such factor. This proves irreducibility and justifies~\eqref{eq:field}.

\emph{Matrix entries.} For $0\le i<k\le8$, we evaluate both sides of~\eqref{eq:cert} on $(e_i,e_k)$. Equations~\eqref{eq:bracket} and~\eqref{eq:basepolar} give
\begin{alignat}{2}
 d_{ik}(u,v)&=D(u,v)(e_i,e_k)&{}&{}=u[i]\,v[k]+u[k]\,v[i],\notag\\
 b_{ik}(b,c)&=B_{\overline b,\,\overline c}(e_i,e_k)
 &{}&{}=\Tr\bigl(\overline b\,(\theta^{2i+k}+\theta^{i+2k})+\overline c\,(\theta^{4i+k}+\theta^{i+4k})\bigr).\label{eq:bik}
\end{alignat}
All these matrices are symmetric with zero diagonal, since the forms are alternating over $\F_2$. Thus they agree if and only if they agree at the $\binom92=36$ positions above the diagonal. The $(i,k)$ entry of $G_j$ is $\sum_{s=0}^2 j[s]\,d_{ik}(u_{2^s},v_{2^s})$. Consequently, to prove~\eqref{eq:cert} it suffices to verify
\begin{equation}\label{eq:entrycheck}
 d_{ik}(u,v)+\sum_{s=0}^2 j[s]\,d_{ik}(u_{2^s},v_{2^s})=b_{ik}(b,c).
\end{equation}

\emph{Field operations.} To compute the right-hand side of~\eqref{eq:entrycheck}, we need the powers of $\theta$ in~\eqref{eq:bik}. Multiplication by $\theta$ shifts the coefficient bits one place to the left. To remove a term of degree nine, add the coefficient vector of $g$, whose label is $2^9+2^4+1=529$. Thus the label $a'$ of $\theta\overline a$ is
\[a'=\begin{cases}
 2a,&2a<512,\\
 (2a)\oplus529,&2a\ge512 .
 \end{cases}\]
Starting with the label $1$ of $\theta^0$, this rule gives every power of $\theta$ in~\eqref{eq:bik}. To compute $\overline b\theta^d=\sum_{i=0}^8 b[i]\theta^{d+i}$, add the labels of $\theta^{d+i}$ bitwise modulo two over the indices with $b[i]=1$. The same rule applies to $\overline c$.

Let $z$ be the argument of the trace in~\eqref{eq:bik}. Put $y_0=z$, $w_0=0$ and calculate
\[w_{s+1}=w_s+y_s,\qquad\quad y_{s+1}=y_s^2\quad(0\le s\le8).\]
By induction, $y_s=z^{2^s}$ and $w_s=\sum_{i=0}^{s-1}z^{2^i}$, so $w_9=\Tr(z)$. For each $j\in\{3,5,6,7\}$, the two sides of~\eqref{eq:entrycheck} agree in all $11\binom92=396$ comparisons. This verifies~\eqref{eq:cert} in all $11\cdot4\cdot36=1584$ entries.

\section{Computing the Invariants at Length 512}\label{app:invariants}
We now use the representatives verified in Appendix~\ref{app:cert} to compute the pair $(\dim H,J)$ that distinguishes the eleven codes in Table~\ref{tab:examples}.

\emph{Ranks and additive lines.} Form $M_1$ and $M_2$ as in Theorem~\ref{thm:eleven}, in increasing order of $j$. Use lexicographic order on the $36$ pairs $(i,k)$ for $M_1$, with $(0,1)$ the highest bit. For $M_2$, take $u$ before $v$ in each pair. Reduce each row by adding an earlier pivot row with the same leading bit until the row vanishes or its leading bit is new. Retain it in the latter case. Each addition lowers the leading bit. The retained rows form a basis, giving $s_C=\rank M_1$ and $p_C=\rank M_2$.

Taking $1\le a<b<a\oplus b\le7$ gives each of the seven lines $\{a,b,a\oplus b\}$ exactly once. The lines are
\begin{equation}\label{eq:lines}
 123,\quad145,\quad167,\quad246,\quad257,\quad347,\quad356 .
\end{equation}
To test additivity, use the coefficient labels $(b_j,c_j)=(0,0)$ for $j=1,2,4$ and the last two entries of the quadruple in column $j$ of Table~\ref{tab:cert} otherwise. On each line $\{i,j,k\}$, $G_i+G_j+G_k=G_{i\oplus j\oplus k}=0$. By~\eqref{eq:cert},
\begin{align*}
 R_i+R_j+R_k
 &=G_i+G_j+G_k+B_{\overline{b_i},\,\overline{c_i}}
                 +B_{\overline{b_j},\,\overline{c_j}}+B_{\overline{b_k},\,\overline{c_k}}\\
 &=B_{\overline{b_i\oplus b_j\oplus b_k},\,\overline{c_i\oplus c_j\oplus c_k}} .
\end{align*}
By Proposition~\ref{prop:base}, the line is additive exactly when $b_i\oplus b_j\oplus b_k=c_i\oplus c_j\oplus c_k=0$.

\emph{Examples for Theorem~\ref{thm:lines}.} In rows~3, 5 and~10 of Table~\ref{tab:examples}, each $G_j+S$ for $1\le j\le7$ contains a form of rank two by Appendix~\ref{app:cert} and Lemma~\ref{lem:polar}, since $0<u<v<512$ in each pair. Thus no such $G_j$ lies in $S$ by Proposition~\ref{prop:base}. Hence $G_1,G_2,G_4$ are independent modulo $S$, so $t=3$ by~\eqref{eq:quotient}, and Theorem~\ref{thm:bound} gives extremality.

Put $p_j=(b_j,c_j)$ and apply $\oplus$ componentwise. The entries below are the sums $p_i\oplus p_j\oplus p_k$ for the lines $ijk$ in~\eqref{eq:lines}.
\[
 \begin{array}{c|ccccccc}
 \text{Row}&123&145&167&246&257&347&356\\ \hline
 3 &(0,0)&(54,44)&(25,499)&(25,499)&(54,44)&(0,0)&(47,479)\\
 5 &(264,230)&(430,477)&(0,0)&(14,422)&(416,123)&(262,320)&(168,157)\\
 10&(194,182)&(360,397)&(446,251)&(379,389)&(429,243)&(7,456)&(209,190)
 \end{array}
\]
The zero pairs occur on $123$ and $347$ in row~3, on $167$ alone in row~5, and on no line in row~10.

\emph{Failure of additivity in row~3.} We apply this test to the lines $123$ and $145$. The first two products share $L_{266}$, so their sum is $L_{213}L_{266}$ since $117\oplus160=213$. This gives the certificate $(213,266,0,0)$ for $j=3$. For $5=1\oplus4$, Table~\ref{tab:cert} gives $\Delta(1,4)=R_1+R_4+R_5$ in the form
\begin{equation}\label{eq:row3}
 D(117,266)+D(59,479)+D(19,109)=B_{\overline{54},\,\overline{44}},
\end{equation}
where the labels on the left specify coordinate functions and the labels on the right specify field elements. For example the bit vectors of $117$ and $266$ have nonzero indices $\{0,2,4,5,6\}$ and $\{1,3,8\}$. Thus their contribution to position $(0,1)$ is one. For $(59,479)$ both integers have bits zero and one set, giving $1+1=0$ in that position. For $(19,109)$ the contribution is one. The sum at $(0,1)$ is zero. On the trace side, $\overline{54}=\theta^5+\theta^4+\theta^2+\theta$ and $\overline{44}=\theta^5+\theta^3+\theta^2$. Hence the trace argument is
\[\overline{54}\,(\theta+\theta^2)+\overline{44}\,(\theta+\theta^4).\]
The labels of $\overline{54}\theta$ and $\overline{54}\theta^2$ are $108$ and $216$. Starting from $\overline{44}$, the labels for multiplication by successive powers $\theta,\theta^2,\theta^3,\theta^4$ are $88,176,352,704\oplus529=209$. Thus the first product has label $108\oplus216=180$ and the second has label $88\oplus209=137$.
The sum has label $61$. Its successive conjugates, starting with the element itself, have labels
\[61,\enspace 371,\enspace 363,\enspace 43,\enspace 103,\enspace 191,\enspace 326,\enspace 88,\enspace 456.\]
Their bitwise sum is zero, so the trace is zero. For a check of every position, the nine integer row labels of both sides of~\eqref{eq:row3}, with column $k$ encoded by bit $k$, are
\[144,\enspace 508,\enspace 290,\enspace 386,\enspace 131,\enspace 198,\enspace 290,\enspace 59,\enspace 78.\]
The field coefficient pair in~\eqref{eq:row3} is nonzero. Thus $\Delta(1,4)$ has rank six, realizing the equality of the upper and lower rank bounds in Lemma~\ref{lem:line}.

In this row only $j=5,6$ have nonzero coefficient pairs, and these pairs differ. A line meeting just one of these indices has a nonzero coefficient sum. A line meeting both also has nonzero sum, since the two pairs differ. Among~\eqref{eq:lines} just $123$ and $347$ avoid both points. Consequently $\lambda=2$ and $J=42+48=90$. The first three independent forms $G_1,G_2,G_4$ give dimension three modulo $S$. For each $j$, $G_j$ lies in $\Span{G_1,G_2,G_4}\subseteq U_C$. Hence $R_j+G_j$ belongs to $U_C\cap S$. Conversely a combination of the $R_j$ lying in $S$ must have its $G_j$ terms sum to zero by independence modulo $S$. Thus $U_C\cap S$ is spanned by precisely the correction terms $R_j+G_j$. The two distinct nonzero coefficient pairs are independent over $\F_2$ and give two more dimensions in $S$, so $s_C=3+2=5$.

Reading the seven pairs in the order $1,2,\ldots,7$ and clearing the highest nonzero bit at each elimination gives six nonzero pivot rows, with labels $117,266,160,59,19,11$ in order of insertion. Thus $p_C=6$ and $\dim H=12$. For example, $479\oplus266=213$, $213\oplus160=117$, and $117$ reduces to zero against the first pivot. The last new pivot comes from $109\oplus117=24$ and $24\oplus19=11$.

\emph{A rank-five triple in row~10.} In rows~10 and~11, $\lambda=0$, so~\eqref{eq:no-line} involves all $35$ triples. For each $\{a,b,c\}$, stack the two basis vectors of each plane in a $6\times9$ binary matrix of rank $\dim(E_a+E_b+E_c)$. For the triple $236$ in row~10, Tables~\ref{tab:examples} and~\ref{tab:cert} give the six rows $106,139,54,217,82,280$. The leading bits of the first three are $6,7,5$. The fourth row reduces in three steps,
\[217\oplus139=82,\qquad 82\oplus106=56,\qquad 56\oplus54=14 .\]
The pivot $14$ has leading bit $3$. The fifth row $82$ reduces to $14$ by the last two steps and then to zero. The last row $280$ supplies the new leading bit $8$, giving rank five. Thus $236$ is one of the two triples counted by $n_5$ in row~10.

\section{Reproducing the Computations}\label{app:reproduce}
Starting from the generator pairs in Table~\ref{tab:examples}, the script \texttt{verify.js} recovers the certificates in Appendix~\ref{app:cert} and computes the invariants of Appendix~\ref{app:invariants} for all eleven codes. It requires only Node.js. Run \verb|node verify.js| to check the invariants, weight frequencies and support counts. To print the seven representatives and their coefficients for each code in JSON format, run \verb|node verify.js --certificates|.

\emph{Recovering the representatives.} The space of alternating forms has dimension $\binom92=36$, and $S$ has dimension $18$. Use the ordered basis $B_{e_0,0},\ldots,B_{e_8,0},B_{0,e_0},\ldots,B_{0,e_8}$ of $S$, which is independent by Proposition~\ref{prop:base}. Reduce its 36-bit rows to echelon form, keeping the corresponding 18-bit coefficient vectors. Eliminating the pivot positions of any alternating form leaves a remainder on $36-18=18$ free positions. Two forms give the same remainder precisely when their difference belongs to $S$, since no nonzero row combination of the basis can vanish at every pivot. The remainder thus labels a coset in $\Alt(V)/S$. This ambient quotient has dimension $18$, while the particular subspace $K=T/S$ for each row has dimension three. A plane of linear functions has three nonzero elements, with labels $u,v,u\oplus v$. Enumerating
\[1\le u<v<u\oplus v\le511\]
visits each plane once. Indeed, its two least nonzero labels determine the third as their bitwise sum. Conversely the inequality chooses exactly these two labels in increasing order. There are $(511\cdot510)/(3\cdot2)=43\,435$ planes, since each has six ordered bases. Store each plane at the quotient label of $D(u,v)$. No two entries collide by the uniqueness argument in Theorem~\ref{thm:bound}, applied to the full ambient code $\RM(2,9)$. Given three candidate generators, it suffices to check that their seven nonempty sums index occupied entries. The zero coset has no entry, so this also detects any dependence.

To recover the coefficient pair in~\eqref{eq:cert}, retain the coordinates of the basis vectors of $S$ during elimination. The reduction of the difference $R_j+G_j$ has zero remainder. In the stated basis order the first nine coefficients are $b_j[i]$ and the last nine are $c_j[i]$, in each case for $i=0,\ldots,8$. This test certifies a proposed row independently of the way it was selected.

\emph{Checking the frequencies.} The ranks of the forms in $T$ give an independent check of the weight distribution in Example~\ref{ex:nine}. Since the three added forms are independent modulo $S$, adjoining them to the basis of $S$ gives a basis of $T$. To count every form once, enumerate all $2^{21}$ binary combinations of the 18 basis forms and the three added forms in each row, reducing each $9$ by $9$ matrix to compute its rank. The counts for the even ranks $\nu$ are
\begin{equation*}
\begin{array}{c|rrrrr}
 \nu&0&2&4&6&8\\ \hline
 \#\{R\in T:\rank R=\nu\}&1&7&2352&336\,168&1\,758\,624 .
\end{array}
\end{equation*}
The sum of the five counts is $2\,097\,152=2^{21}$. By~\eqref{eq:coset} the frequency at each weight in a pair is the rank count times $2^\nu$. For the four nonconstant pairs the products are
\[7\cdot4=28,\qquad 2352\cdot16=37\,632,\qquad
 336\,168\cdot64=21\,514\,752,\qquad
 1\,758\,624\cdot256=450\,207\,744.\]
The center has the remaining $2^{31}-2-2(28+37\,632+21\,514\,752+450\,207\,744)$ words, namely $1\,203\,963\,334$. These numbers recover the first half of Table~\ref{tab:numeric} without the moment equations.

\emph{Checking the support counts.}
To verify the counts in Tables~\ref{tab:examples} and~\ref{tab:ghw9}, the program constructs the $28$ minimum supports of each code from its seven rank-two forms. It represents them as binary vectors of length $512$, computes their span dimension, and checks all $\binom{28}{2}=378$ unordered pairs directly. For rows 1 and 2 the program removes the repeated coordinates of $H$, enumerates independent unordered triples of words, and divides the number at the minimum support by $(7\cdot6\cdot4)/3!=28$, the number of unordered bases of a binary three-space. The three successive basis vectors can be chosen in $7,6,4$ ways because their predecessors span $1,2,4$ vectors, respectively, out of eight. Each unordered basis admits $3!$ orderings, leaving $28$ unordered bases in each three-dimensional subcode. Dividing the number of minimizing unordered triples by $28$ therefore counts each subcode once and recovers $70$ and $16$ attaining subcodes.

For all eleven rows a further check enumerates pairs and independent triples of minimum words, identifying two bases if their sets of nonzero linear combinations coincide. For this enumeration to be exhaustive, every attaining subcode must have a basis of minimum words. In type (I) every nonzero word in an attaining subcode supported in one half is nonconstant affine on that half, hence has weight $q/4$ after repetition. In type (II) the even-weight space on $r+1$ positions is spanned by the $r$ weight-two words containing a fixed position, which become minimum words after repetition. For the even-weight space on four positions, for example, the three weight-two words joining a fixed position to the other three form such a basis.

For the remaining rows, the attaining two-dimensional subcodes have at least two minimum words. In dimension three, Theorem~\ref{thm:boundary} gives either at least five minimum words, which must span the subcode, or exactly three forming a basis when $\lambda=0$. Thus all the listed minima and counts are covered.

\end{document}